%% file: CR_main_v3.tex
\documentclass[conference]{IEEEtran}
\IEEEoverridecommandlockouts
\usepackage{cite}
\usepackage{amsmath,amssymb,amsfonts}
\usepackage{algorithmic}
\usepackage{graphicx}
\usepackage{textcomp}
\usepackage{xcolor}
\def\BibTeX{{\rm B\kern-.05em{\sc i\kern-.025em b}\kern-.08em
    T\kern-.1667em\lower.7ex\hbox{E}\kern-.125emX}}

\usepackage[acronyms,nonumberlist,nopostdot,nomain,nogroupskip]{glossaries}
\input{acronyms.tex}

\usepackage[bookmarks=false]{hyperref}

\usepackage[font=small]{caption}
\usepackage[font=footnotesize]{subcaption}
\usepackage{booktabs} 
\usepackage[utf8]{inputenc}
\usepackage{pgfplots}
\DeclareUnicodeCharacter{2212}{−}
\usepgfplotslibrary{groupplots,dateplot}
\usetikzlibrary{patterns,shapes.arrows}
\pgfplotsset{compat=newest}

\usepackage{notation}
\usepackage{multirow}

\usepackage{tabularx}
\usepackage{subcaption}

\usepackage[most]{tcolorbox}
\tcbuselibrary{theorems}

\newtcbtheorem{Definitions}{Summary}%
{colframe=black,colback=white,fonttitle=\bfseries}{}

\usetikzlibrary{positioning}
\usepackage{flushend}

\begin{document}

\title{A Reinforcement Learning Scheduling Switching Algorithm for Joint Communication and Control of Teleoperated Industrial~Robots}

\author{\IEEEauthorblockN{Giacomo Avanzi$^{\star }$, Marco Giordani$^{\star }$, Malte Schellmann$^{\dagger }$, Josef Eichinger$^{\dagger }$, Michele Zorzi$^{\star }$}
\IEEEauthorblockA{$^{\star }$ WiLab/CNIT and University of Padova, Italy.
Email:	{\{avanzi,giordani,zorzi\}@dei.unipd.it}\\
$^{\dagger }$ Huawei Technologies, Munich Research Center, Germany. \{malte.schellmann,joseph.eichinger\}@huawei.com.}}


\maketitle
\begin{abstract}
\Gls{iiot} applications in smart factories require \gls{urllc} to support time-critical control processes such as the remote control of \glspl{agv}. In this scenario, the performance of the control system strictly depends on the design of the underlying communication network, a paradigm referred to as \gls{jcc}. 
Currently, \gls{5g} \gls{nr} networks schedule resources based on fixed \gls{gbs} or \gls{gfs} configurations, which may be suboptimal given the dynamic and reconfigurable nature of \gls{iiot} networks.
In this paper, we propose a novel scheduling algorithm based on two concurrent \gls{rl} agents, able to switch between \gls{gbs} and \gls{gfs} depending on network and control performance, and the type of traffic.
We consider a scenario where multiple \glspl{agv} follow a predefined trajectory based on driving commands they receive from a remote 5G NR controller, and different traffic regimes. Simulation results demonstrate that the proposed algorithm outperforms static 5G NR GBS and GFS implementations
in terms of both network and control metrics.
\end{abstract}

\glsresetall



\begin{tikzpicture}[remember picture,overlay]
\node[anchor=north,yshift=-10pt] at (current page.north) {\parbox{\dimexpr\textwidth-\fboxsep-\fboxrule\relax}{
\centering\footnotesize This paper has been accepted for publication in the 2026 IEEE Global Communications Conference (GLOBECOM). \textcopyright 2026 IEEE. \\
Please cite it as: G. Avanzi, M. Giordani, M. Schellmann, J. Eichinger and M. Zorzi, ``A Reinforcement Learning Scheduling Switching Algorithm for Joint Communication and Control of Teleoperated Industrial Robots,'' in Proc. IEEE Global Communications Conference (GLOBECOM), 2026.\\
}};
\end{tikzpicture}

\section{Introduction}

Future \gls{6g} mobile systems will support advanced \gls{iiot} applications, where connected devices (e.g., computing servers, sensors, actuators, machines, and autonomous robots) are wirelessly interconnected within smart factories \cite{giordani6g}. These systems enable critical functionalities such as real-time monitoring, diagnostics, teleoperated driving, predictive maintenance, and process automation \cite{cheng2018IIOT}. In this context, some applications require \gls{urllc}, with target reliability up to 99.999\%, and \gls{e2e} latency down to 1 ms \cite{5gacia}. 

Recent research efforts have focused on \gls{jcc}, as a new approach to design \gls{iiot} networks based on the requirements of an underlying control system~\cite{2007ncs}. This paradigm is particularly relevant for inter-machine communication, such as cooperative \glspl{agv}, where the stability of the control loops is directly affected by the communication performance, especially latency and packet loss.
Notably, in factory scenarios where multiple \glspl{agv} operate simultaneously and share common network resources, the performance of the control system depends on the interaction with the scheduler at the \gls{ran}~\cite{cuozzo2022sps}. According to the \gls{3gpp} \gls{5g} \gls{nr} specifications~\cite{38300}, \gls{ul} resources can be scheduled centrally at the \gls{gnb}, for example via \gls{gbs}, or autonomously by the \glspl{ue} via \gls{gfs}.

In the 3GPP, it is generally assumed that \glspl{ue} generate data according to specific, predefined, and predictable traffic patterns, so that a single (fixed) scheduler (e.g., GBS or GFS) can effectively address the application requirements.
However, the stochastic and time-varying nature of industrial wireless environments may render static schedulers inadequate.
In fact, \gls{iiot} networks can dynamically reconfigure to adapt to different market needs and production processes depending, for example, on the product requirements (e.g., time-to-market) and complexity (e.g., production time), or to handle new unpredictable traffic regimes.
Sometimes, it may not be possible to anticipate these changes in advance, which may require the scheduler to adapt dynamically during operation.
Along these lines, \gls{rl} has emerged as a valuable solution to optimize resource scheduling in time-varying and unpredictable network environments~\cite{drl}, based on target \gls{qos} requirements or traffic priorities. For example, the authors in~\cite{drl1} proposed a new \gls{rl} scheduler to deal with time-sensitive traffic in 5G networks. A similar strategy, also based on \gls{rl}, was proposed in \cite{drl2} to support \gls{urllc}. However, most existing works focus predominantly on network performance, thereby neglecting the impact of scheduling decisions on the stability of the underlying control~system.

To address this gap, in this paper we propose a novel scheduling framework (HYB) able to detect possible changes in the status of the network, the characteristics of the generated traffic, and the requirements of the control process, and dynamically switch between GBS and GFS accordingly.
The algorithm is based on two \gls{rl} agents, namely the \gls{sma}, that selects the optimal scheduling mode for each AGV (GBS or GFS), and the \gls{rma}, that determines the (optimal) number of resources to allocate to the GBS and GFS AGVs. 
We simulate a scenario where multiple \glspl{agv} move along a predefined trajectory based on driving commands they receive from an external 5G NR controller, and the control error is measured as the deviation between the planned and actual trajectories of the AGVs.
The framework is implemented in a simulator based on \gls{ros 2} and Gazebo, to evaluate both network and control performance and the interaction between the two. 
We consider two concurrent traffic regimes (High Priority (HP) and Low Priority (LP)), characterized by different data rates and service requirements, to demonstrate the adaptability of our proposed algorithm. Our results show that HYB outperforms static 5G NR schedulers in terms of both latency and \gls{plr}, and also reduces the control error by more than $70\%$ and $57\%$ compared to GBS and GFS, respectively.

The paper is organized as follows.
In Sec.~\ref{sec:model} we present our simulation scenario and framework.
In Sec.~\ref{sec:algorithm} we describe the proposed scheduling switching algorithm's components. In Sec.~\ref{sec:performance} we discuss our main numerical results. In Sec.~\ref{sec:conclusions} we conclude the paper with suggestions for future work.

\section{System Model}
\label{sec:model}
In this section we describe our simulation scenario (Sec.~\ref{sub:scenario}) and simulation framework (Sec.~\ref{sub:simulator}).

\subsection{Simulation Scenario}
\label{sub:scenario}
Our simulation scenario, based on \cite{bragato2025ncs}, considers a smart factory where $N$ \glspl{agv} transport raw materials and finished products between the warehouse and the factory floor. Each \gls{agv} is equipped with an onboard \gls{lidar} sensor for environment perception, localization, and obstacle detection. 
Under normal conditions, \glspl{agv} move autonomously along predefined paths using an onboard control system (e.g., by following visual markers on the floor). 
However, in case they lose the track or encounter temporary obstacles, the \glspl{agv} can be teleoperated remotely by an external controller deployed at a 5G NR \gls{gnb}.
To do so, each AGV transmits sensory and odometry data to the gNB for processing. The gNB,
in turn, uses the received data to compute the
absolute position and orientation of the AGV with respect to the room. Based on this information,
the gNB returns driving control commands to ensure that the AGV follows the desired trajectory. 
Specifically, we use two simple Proportional-Integral–Derivative (PID) controllers, which compute the linear and angular velocities that the AGV should set to minimize the control error $\epsilon$ between its position and orientation on the current trajectory $p$ and the optimal/desired trajectory $p^*$, i.e.,
\begin{equation} \label{eq:normalized_error}
    \epsilon = \frac{1}{t_1-t_0} \int_{t_0}^{t_1} \left\| \Big(p^*(t),p(t)\Big) \right\|_2 dt,
\end{equation}
where $||\cdot||_2$ is the Euclidean distance between $p^*$ and $p$.

Data transmission is managed by the 5G NR \gls{ran}, and is influenced by the type of scheduler, i.e., \gls{gbs} or \gls{gfs}.\footnote{For completeness, 5G NR also supports Configured Grant Scheduling (CGS), which permits the gNB to pre-allocate radio resources without explicit scheduling requests and grants from/to the AGVs, thus reducing the latency. However, we proved in~\cite{cavallero2023new} that CGS performs well only if the traffic is deterministic and periodic, which is not the case in the considered \gls{iiot} scenario. Therefore, in this paper we only focus on GBS and GFS.}  \gls{gbs}~\cite{36213} is fully centralized, which  ensures no collisions and good reliability, but generally involves additional overhead and delay for sending and receiving scheduling requests and grants between the \gls{ue} and the \gls{gnb}. On the other hand, \gls{gfs}~\cite{liu:2021:jsac_grant_free} is fully distributed, and allows \glspl{ue} to choose autonomously the radio resources to use for transmission. This approach eliminates the need to distribute scheduling requests and grants and promotes low latency,  even though it comes with lower reliability due to possile collisions and retransmissions, especially in congested networks~\cite{pase2026disnets}. 
Notably, the performance of the controller, measured in terms of $\epsilon$, depends on the performance of the underlying scheduler implementation, so this scenario is an example of \gls{jcc}.

\subsection{Simulation Framework}
\label{sub:simulator}
To evaluate the proposed scheduling switching algorithm, we extend the control simulator presented in~\cite{bragato2025ncs} with a new network module. Specifically, the simulation platform combines three components:
\begin{itemize}
    \item Gazebo~\cite{gazebo}, which is used to simulate the actual physics of the \glspl{agv}. Gazebo also generates the sensors' perception and odometry data at the AGVs as a flow of packets, that will be eventually transmitted to the controller.
    \item ROS 2~\cite{ros2}, which is responsible for the control of the AGVs itself, and provides the communication
middleware for the robotic agents. Specifically, it gets the position of the AGVs, and publishes the control commands to a topic to adjust the AGVs trajectories.
\item A new network simulator, which is used to model: (i) the scheduler, specifically GBS, GFS, and the proposed switching agents (described in Sec.~\ref{sec:algorithm}); (ii) the channel between the UEs (AGVs) and the gNB (controller); (iii) the 5G NR protocol stack. It also computes network metrics like \gls{e2e} delay and the \gls{plr}. 
\end{itemize}
 
This integration permits to create a seamless interaction between the robotic environment and the network, and to evaluate the performance of the schedulers and the resulting impact on the control system.

\section{The Proposed Scheduling Switching~Algorithm}
\label{sec:algorithm}
\subsection{Optimization Algorithm}
\label{sub:framework}

An \gls{rl} framework is modeled as a Markov Decision Process (MDP) $\langle \mathcal{S}, \mathcal{A}, \mathcal{P}, \mathcal{R}, \gamma \rangle$ \cite{sutton2018reinforcement}, where $\mathcal{S}$ and $\mathcal{A}$ denote the state and action spaces, respectively, while $\mathcal{P}$ defines the state transition probabilities. $\mathcal{R}$ represents the reward function and $\gamma \in (0,1)$ the discount factor.


The agent's objective is to determine an optimal policy $\pi^*$ that maximizes the expected return $G_t = \sum_{k=0}^{\infty} \gamma^k R_{t+k}$, defined as the cumulative discounted reward from time $t$. 


Our scheduling switching algorithm involves two \gls{rl} agents: the \gls{sma} (described in Sec.~\ref{sub:sma}) and the \gls{rma} (described in Sec.~\ref{sub:rma}). Both agents are deployed at the gNB. The switching procedure follows a two-step decision process. In the first step, the \gls{sma} selects the optimal scheduling mode for each \gls{agv} (namely, GBS or GFS), and classifies them into two groups accordingly. 
Subsequently, the \gls{rma} decides how the network resources, i.e., \glspl{rb}, are distributed across the two groups. 
Every switching opportunity occurs at regular intervals of $\tau$ simulated steps. At each opportunity, the \gls{sma} and \gls{rma} build their states, take actions, and update their acting policy (if necessary) according to the received reward from the simulated environment.
The \gls{sma} and \gls{rma} are designed to support both GBS and GFS in parallel.

\subsection{\acrfull{sma}} 
\label{sub:sma}
This agent learns the optimal scheduling mode for each \gls{ue} (GBS or GFS) over time. 
We provide the following definitions of state $\mathcal{S}$, action $\mathcal{A}$, and reward $\mathcal{R}$.

\paragraph{State} 
The SMA collects several measurements related to both the network and the control performance of \gls{agv}$_i$, $i\in\{1,\dots,N\}$: the \gls{ul} buffer size and the number of transmitted and successfully received packets, which reflect the current traffic load and potential congestion level of the network; the average packet delivery time, which is strictly related to the \gls{e2e} latency; the average \gls{ul} \gls{pcr}, which reflects the reliability of the network with respect to the control requirements; the most recent position of \gls{agv}$_i$ notified to the controller and the desired position according to its planned trajectory, which can be used to compute the corresponding control error $\epsilon$. 

Moreover, the \gls{sma} state vector includes the number of \glspl{rb} allocated by the \gls{rma} to the \gls{gbs} and \gls{gfs} AGVs, as it directly determines the transmission capacity of each scheduling mode. This information is essential for the SMA to accurately evaluate the system conditions and select the most appropriate number of \glspl{agv} for each scheduling mode.

\paragraph{Action} 
The scheduler for each AGV: \gls{gbs} or~\gls{gfs}.

\paragraph{Reward}
The reward is defined as a function of the network metrics and of the most recent control error $\epsilon_i$ of \gls{agv}$_i$ at the controller. 
We assume that the control error is computed
only when a new packet is received by the controller. If this is not the case, an arbitrary large value $M$ is considered, to discourage the agent from choosing the current scheduling mode, and rather switch to the other, since the controller has not received any packets, potentially due to network congestion causing collisions and undelivered packets.
In our previous work~\cite{bragato2025ncs} we proved that the control error $\epsilon$ mostly depends on the \gls{plr}, which in turn depends on the \gls{pcr}.
Moreover, the performance of the network also depends on the packet delivery time $\delta_i$. Therefore, $\delta_i$ shall also be considered in the reward function definition to minimize the \gls{e2e} delay, even when $\epsilon$ is small.
Specifically, the reward $R_{\rm SMA}$ is defined~as
\begin{equation}
\label{eq:reward}
    R_{\rm SMA} = \begin{cases}
        - \beta \epsilon_i - (1-\beta)\delta_i&\text{if AGV$_i$ receives data }\\
        -M&\text{otherwise}. 
    \end{cases}
\end{equation}

In Eq.~\eqref{eq:reward}, the weight $\beta \in [0, 1]$ governs the trade-off between control and network performance, while $M$ acts as a penalty, since $\epsilon_i$ cannot be computed without a received packet. Notice that $M$ must be set sufficiently large so that it dominates the reward whenever a packet is lost.

\paragraph{Algorithm} 
The \gls{sma} is trained according to a single-agent \gls{ppo} algorithm~\cite{ppo} since, contrary to more traditional methods like Q-learning, 
it is more suitable to manage non-stationary multi-agent environments as the size of the network, i.e., the number of agents/AGVs, increases.
Specifically, \gls{ppo} is a model-free method where a policy $\pi_\theta$ is improved based on \gls{sgd} by interacting with the environment, and iteratively optimizing a clipped surrogate objective function $L^{\text{CL}}(\theta)$. Specifically, $L^{\text{CL}}(\theta)$ is defined as
\begin{equation}
L^{\text{CL}}(\theta)=\mathbb{E}_t\!\big[\min(r_t(\theta)\hat{A}_t,\text{clip}(r_t(\theta),1-\varepsilon,1+\varepsilon)\hat{A}_t)\big],
\end{equation}
where the ratio $r_t(\theta) = {\pi_\theta(a_t \mid s_t)}/{\pi_{\theta_{\text{old}}}(a_t \mid s_t)}$
measures the divergence between the updated policy $\pi_\theta$ and the behavior policy $\pi_{\theta_{\text{old}}}$, 
$\hat{A}_t$ estimates the advantage function, and $\varepsilon$ is a hyperparameter to disincentivize large policy~updates.

However, since exploration is encouraged in PPO, the final objective function maximized at each iteration becomes
\begin{equation}
L_t(\theta, \phi) = \mathbb{E}_t\!\big[L^{\text{CL}}_t(\theta) - c_1 L^{\text{VF}}_t(\phi) + c_2 S(\pi_\theta)\big],
\end{equation}
which includes the mean squared error $L^{\rm VF}$ between a state-value function $V_\phi(s_t)$ (i.e., an estimation of the expected return from state $s_t$) and the target return $G_t$, and the entropy $S(\pi_\theta)$ of the policy. Constants $c_1$ and $c_2$ are hyperparameters that balance the contribution of the two terms. 

Training is performed on trajectories of length $T$, split into mini-batches of size $M_{\rm mb}$. The estimator $\hat{A}_t$ is approximated via Generalized Advantage Estimation (GAE) \cite{gae} technique.

The implementation of this model involves two \glspl{nn}, namely the actor to represent policy $\pi_\theta$, and the critic to represent $V_\phi$.

\subsection{\acrfull{rma}}
\label{sub:rma}
This agent determines the (optimal) number of \glspl{rb} to allocate to the \gls{gbs} and \gls{gfs} schedulers, based on the global status of the \glspl{agv} in the network. We provide the following definitions of state $\mathcal{S}$, action $\mathcal{A}$, and reward $\mathcal{R}$.
    
\paragraph{State} The \gls{rma} collects measurements related to the current scheduling configuration and resource allocation of the system: the number of \glspl{agv} $N_s$ operating in scheduling mode $s\in \{\text{GBS, GFS}\}$ based on the SMA decision, and the number of \glspl{rb} allocated to each mode $s$ in the previous decision step. 

\paragraph{Action} The number of \glspl{rb} for \gls{gbs} and~\gls{gfs} AGVs.

\paragraph{Reward} The reward is defined as a function of the control error $\epsilon_i$, $i\in\{1,\dots,N\}$, i.e.,
\begin{equation}
    R_{\rm RMA} = \frac{1}{N}{\sum_{i=1}^N \epsilon_i}.
\end{equation}

Since the RMA action consists of the number of RBs allocated to the \gls{gbs} and \gls{gfs} AGVs, minimizing the average control error implicitly allocates more RBs to the AGVs currently experiencing the higher aggregated control error. With this formulation, the agent is therefore encouraged to prioritize the AGVs with a larger control error, i.e., allocate more RBs, in the attempt to improve data transmission performance, and mitigate the effects of possible communication errors (e.g., delivery time and \gls{plr}) on the control system.

\paragraph{Algorithm} The RMA is trained according to a single-agent PPO, as for the~SMA.

\section{Performance Evaluation}
\label{sec:performance}

    \begin{table}
        \centering
        \vspace{0.03in}
        \caption{Simulation parameters.}
        \label{tab:simulation_parameters}
        \begin{tabular}{l|l}
            \hline
            Parameter & Value\\
            \hline
            Number of UEs/agents/AGVs ($N$) & $10$\\
            Carrier frequency ($f_c$) & 3.5 GHz \\
            Bandwidth ($B$) & 60 MHz \\
            Number of available RBs ($U$) & 84 \\
            Frame rate ($f$) & 100 Hz\\
            Packet size in $\{\text{HP, LP}\}$ traffic & \{640, 10\,240\} B\\
            Latency threshold for HP traffic & 1 ms \\
            SMA reward parameters ($\{\beta, M\}$) & \{0.5, 50\}\\
            Discount factor ($\gamma$) & 0.95 \\
            GAE control parameter ($\lambda$) & 0.95 \\
            Number of neurons in hidden layers ($n_N$) & 64 \\
            Learning rate ($\alpha$) & $10^{-4}$\\
            PPO hyperparameters ($\{\varepsilon, c_1,  c_2\}$) & \{0.2, 0.5, 0.001\}\\
            Length of a trajectory ($T$) & 128 steps\\
            Mini-batch size ($M_{\rm mb}$) & 32 steps \\
            Switching opportunity period ($\tau$) & 20\,000 simulated steps \\
            \hline
        \end{tabular}
    \end{table}
    
In this section, we first describe our simulation parameters (Sec.~\ref{sub:params}), and then present our numerical results (Sec.~\ref{sub:numerical-results}), obtained using the simulation framework described in Sec.~\ref{sub:simulator}.

\subsection{Simulation Parameters}
\label{sub:params}
The simulation parameters are summarized in Table~\ref{tab:simulation_parameters}.
\paragraph{Network} We consider a 5G NR communication network between the \glspl{ue}/\glspl{agv} and the gNB/controller at a carrier frequency $f_c=3.5$ GHz and with a bandwidth $B=60$ MHz. We use numerology 2, which results in $U=84$ \glspl{rb} and an \gls{ofdm} symbol duration of 16.67 $\mu$s. The \gls{gnb} (\gls{ue}/\gls{agv}) has a transmission power of 30 (23) dBm. 
The channel model corresponds to the 3GPP Indoor Factory (InF) model designed for \gls{iiot} networks \cite{3GPP_38901}. 
We set $N=10$ \glspl{ue}/\glspl{agv}, each of which is characterized by its own control and communication~parameters.

\paragraph{Trajectory} Each \gls{agv} is initially located at the center of a box (i.e., the factory floor) of size $50\times50$ m$^2$, and follows an eight-shaped trajectory. The maximum speed of the \gls{agv} is in the range $(3,6)$ m/s. 

\paragraph{Application} AGVs are equipped with a \gls{lidar} sensor, and exchange perception data with the gNB at rate~$f$.


\paragraph{Learning algorithms} For the \gls{sma} (RMA), the actor NN has 8 (4) input neurons equal to the size of the state space, and 2 (5) output neurons equal to the size of the action space, i.e., the number of scheduling modes (the number of RBs for GBS and GFS AGVs).  
To reduce the dimensionality of the RMA action space and to simplify the learning process, the number of RBs allocated to each scheduling mode is quantized into 5 discrete values, uniformly spaced between 0 and $U$, where $U$ is the total number of available RBs. Even though this discretization decreases the size of the action space, the resulting set of options remains sufficiently broad for the RMA to learn and converge successfully.
The critic NN has the same architecture as the actor NN, except for the output layer which contains only one neuron, i.e., the state-value function. All NNs have two hidden layers of 64 neurons each. Our \gls{rl} algorithms have been trained in a continuing task, i.e., a single episode with a number of steps proportional to the simulation duration (which depends on the scenario) and the number of \glspl{agv} in the network. In our setup, every step of the RL agents corresponds to 1000 steps of the simulator described in Sec.~\ref{sub:simulator}.

\paragraph{Benchmarks} We compare the performance of our scheduling switching framework (referred to as HYB), against two static 5G NR benchmarks that select one scheduling mode a priori (\gls{gbs} or \gls{gfs}) and use it for all UEs throughout the entire simulation. In both cases, the chosen scheduling mode is allocated the whole set of \glspl{rb} in the available bandwidth.
 For GFS, we simulate RandomK, first proposed in~\cite{pase2026disnets}, in which AGVs autonomously choose and use exactly $K^*$ orthogonal channels (i.e., \glspl{rb}) for each packet transmission, and $K^*$ is optimized via exhaustive search (note that in this case a data packet may be mapped across multiple RBs). 
 We deal with collisions according to two strategies: ``collision recovery'' and ``packet dropping.''
In the first case, if data collision occurs on some \glspl{rb}, 
only the data transmitted on those RBs is retransmitted until correctly received. In this configuration, the \gls{plr} is 0 by design.
In the second case, if data collision occurs on an RB, the entire packet is discarded. This approach avoids retransmissions, but \gls{plr} $>0$.

\paragraph{Metrics} We consider the following evaluation metrics: (i) the average reward over time (in terms of number of steps) relative to the \gls{sma}; (ii) the average control error $\epsilon$; (iii) the average \gls{e2e} latency $\delta$ (aka delivery time), defined as the time from when the packet is generated at the \gls{agv} to the time when it is received at the controller; and (iv) the average \gls{plr}. 

\paragraph{Traffic} 
In normal conditions, $N$ \glspl{agv} transmit large amounts of raw data (e.g., onboard sensor perceptions) of size $P=10\,240$ B, 
representing non-critical control traffic with no latency constraints (e.g., 30-50 ms).
This regime, referred to as Low Priority (LP), results in high traffic and potential packet collisions, especially in GFS, 
which is configured to operate in ``packet dropping'' mode, i.e., retransmissions are disabled in case of collisions to reduce the burden on the channel.

To evaluate the adaptability of our scheduling switching framework, we assume that, at time $t=30$ s, $N_{\rm HP}\leq N$ \glspl{agv} start generating data according to a different traffic regime, referred to as High Priority (HP), representing critical control traffic where \gls{urllc} is essential to ensure stable and safe operation.
In this regime, the control loop must operate in real time, and control commands must be received within a predefined \gls{e2e} latency threshold set to $\tau^{\rm HP}=1$ ms in the simulator; otherwise, packets are discarded.
The HP AGVs transmit relatively small data packets (e.g., state monitoring notifications) of size $P=640$ B, resulting in low traffic. In this case, GFS is configured to operate in ``collision recovery'' mode to ensure~reliability.\footnote{Notice that the HP and LP regimes are intentionally substantially different to clearly illustrate the differences between GBS and GFS, but the framework is flexible to operate with other types of traffic.}

Unlike the static benchmarks, our switching algorithm can dynamically detect when traffic conditions change, and adapt the scheduler according to the concurrent service requirements of the two (different) AGV traffic regimes. The simulation time is set to 60 s, and we fix $N_{\rm HP} = 5$ to create a more challenging environment, so that the optimal scheduling configuration is less obvious.

\begin{figure}[t!]
    \centering
    \input{plots/C_r}
    \vspace{-0.5cm}
    \caption{Average reward during (top) and at the end of the training (bottom) for different traffic regimes.}
    \label{C_r}
\end{figure}
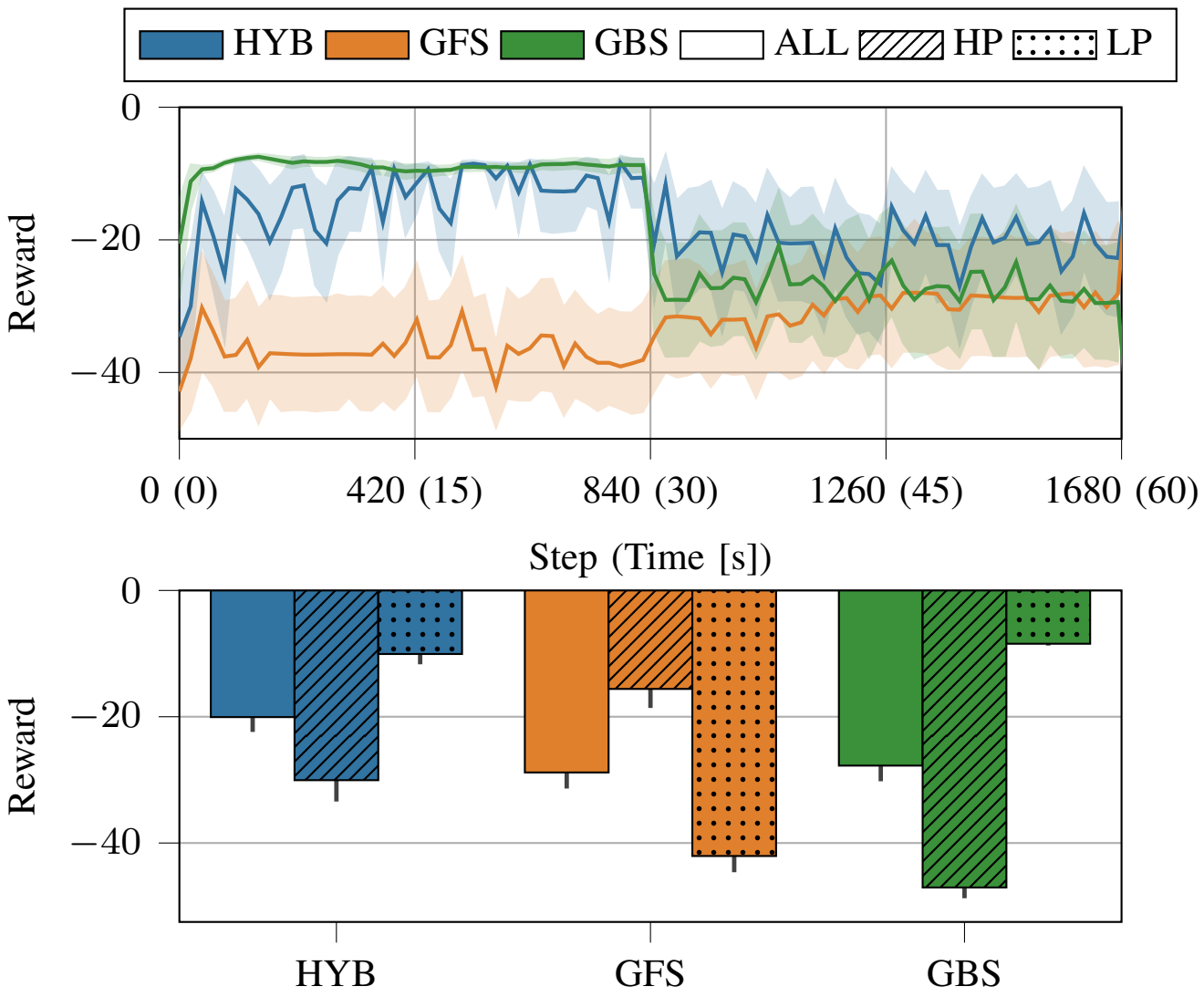

\begin{figure}[t!]
    \centering
    \input{plots/C_network}
    \caption{Delay distribution (left) and average PLR (right) at the end of the training for different traffic regimes.}
    \label{C_network}
\end{figure}
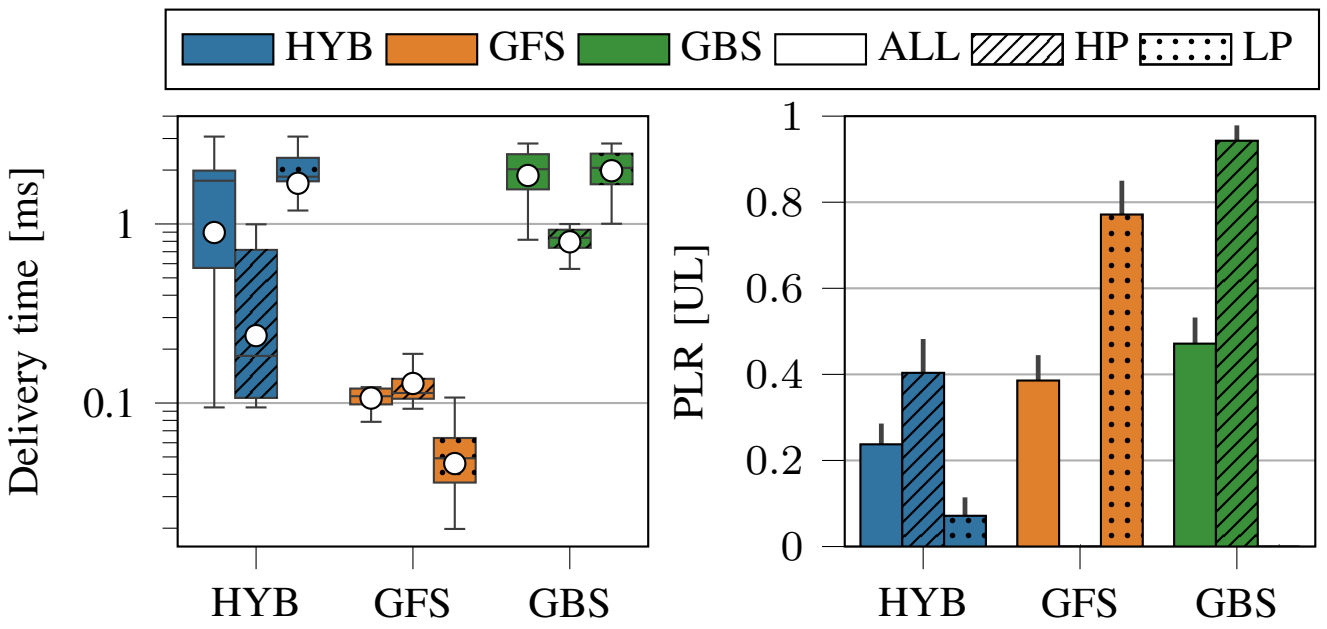

\begin{figure}[t!]
    \centering
    \input{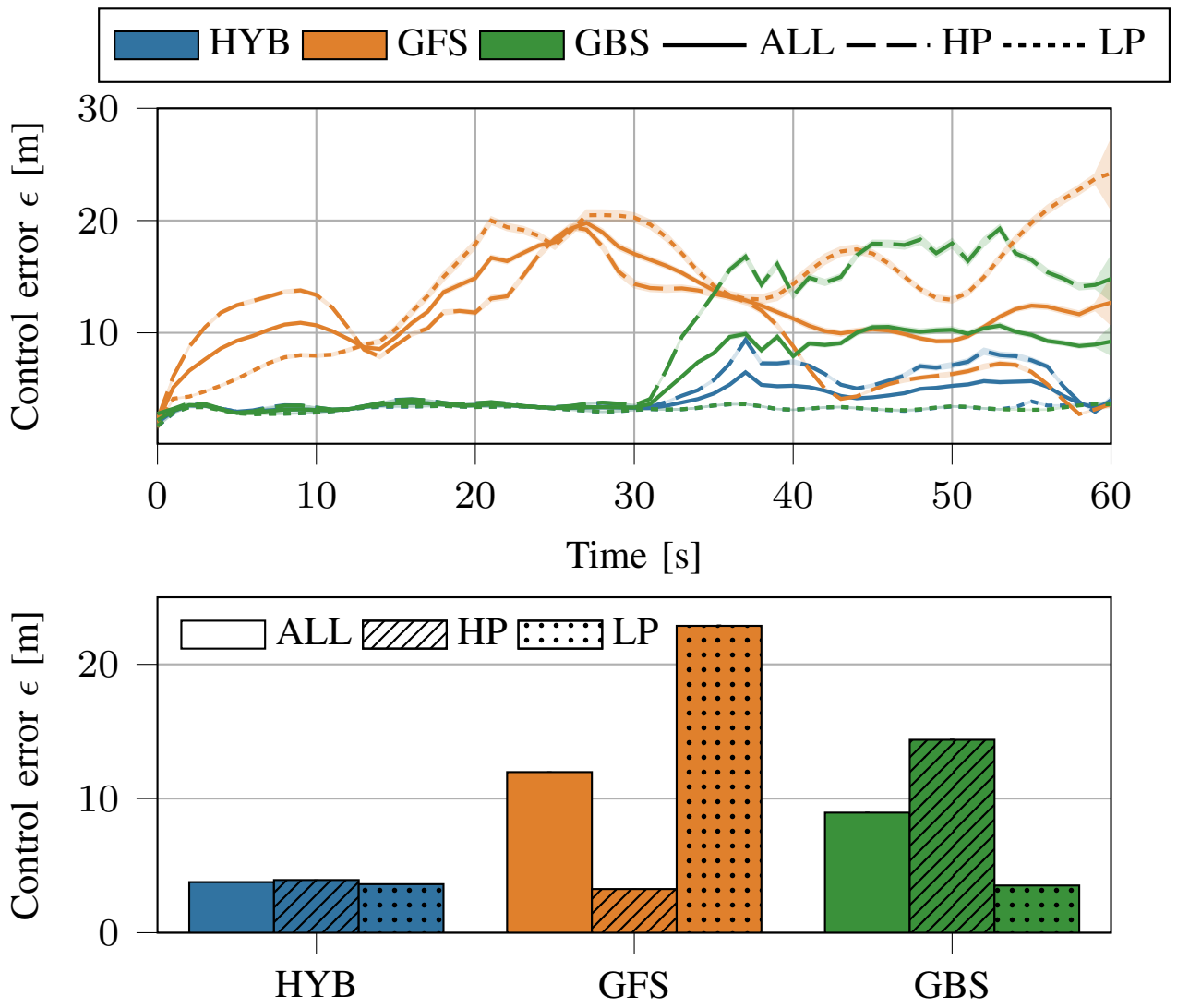}
    \caption{Average control error during (top) and at the end of the training (bottom) for different traffic regimes.}
    \vspace{-0.5cm}
    \label{C_ce}
\end{figure}

\subsection{Numerical Results}
\label{sub:numerical-results}

\paragraph{Static benchmarks}

For $t<30$ s, the network only serves LP AGVs. In this condition, GBS outperforms GFS, as illustrated by the reward in Fig.~\ref{C_r}. This is because GFS suffers from several packet collisions due to network congestion, as multiple AGVs attempt to transmit simultaneously and frequently without central coordination. 
When $t>30$ s, LP and HP AGVs concurrently coexist. In this case, the selection of the scheduler mode is not trivial.
Focusing on the LP AGVs, GBS offers a better reward at convergence than GFS,
as reported in Fig.~\ref{C_r} (bottom). Notably, the \gls{plr} in GFS explodes to around 0.75 (Fig.~\ref{C_network}), and the average control error of GFS is more than 6 times larger than in GBS (Fig.~\ref{C_ce}), up to $\epsilon=23$ m.
On the contrary, GBS guarantees no collisions (\gls{plr} $=0$), and ensures fully reliable communication and control, with $\epsilon=3.5$ m, despite the heavy traffic load. 

Focusing on the HP AGVs, GFS outperforms GBS. 
In fact, RandomK GFS eliminates the need to send and receive scheduling requests and grants, respectively, and achieves a median delivery time smaller than 0.2 ms ($\ll \tau^{\rm HP}$), as depicted in Fig.~\ref{C_network} (left).
Moreover, in HP the network is not particularly congested, so GFS does not experience significant collisions and ensures no packet loss (\gls{plr} $=0$ since GFS operates in ``collision recovery'' mode and retransmissions are enabled), as illustrated in Fig.~\ref{C_network} (right).
On the contrary, the average \gls{plr} in GBS is as large as 0.95, since most of the packets are dropped as they are not successfully delivered within $\tau^{\rm HP}=1$ ms.
Because of that, we see that the average control error increases by 4 times from LP to HP (from 3.5 to 13.5 m, see Fig. \ref{C_ce}), since many control packets are discarded, i.e., the AGV receives fewer commands from the controller and cannot drive along its trajectory effectively. 

From these results, it is clear that a single (static) scheduler is not sufficient to serve all AGVs simultaneously, especially when traffic conditions change unpredictably.

\paragraph{Proposed HYB (ALL)} We now evaluate the proposed HYB scheme. 
Considering the full system (ALL, i.e., all AGVs in the corresponding traffic regimes), at the beginning ($t<30$~s) HYB converges to the reward of GBS, which is the optimal scheduler when only LP AGVs are present, requiring approximately 300 steps (i.e., switching opportunities) to reach convergence.
Then, when there are both HP and LP AGVs ($t>30$~s), HYB is able to learn the type of traffic generated at the AGVs, and dynamically converges to the optimal scheduling policy, selecting GBS for AGVs operating in the LP regime and GFS for those in the HP regime, within roughly 100 steps. 
Specifically, HYB always outperforms the static benchmarks at convergence in terms of reward, with an improvement of up to $30\%$ with respect to both GBS and GFS, as shown in Fig. \ref{C_r} (bottom). Moreover, in Fig. \ref{C_network} we observe that HYB achieves the best network performance compared to fixed GBS and GFS, in particular, a lower delivery time with respect to GBS and a lower PLR with respect to GFS ($-30\%$) and GBS ($-50\%$). Notice that the PLR is not exactly zero due to the exploratory component in the HYB SMA's policy, which is necessary to ensure
continuous adaptation to the scenario.
Finally, HYB provides the lowest control error of $\epsilon=3.5$ m, as illustrated in Fig. \ref{C_ce} (bottom), that is $-57\%$ ($-70\%$) with respect to fixed GBS (GFS). The same trend also appears from Fig. \ref{C_ce} (top), where we observe that $\epsilon$ is quite stable over time for HYB, while for GBS and GFS it exhibits regular spikes and peaks, which may affect the performance of the controller.

However, HYB still comes with some drawbacks.
First, HYB agents require periodic retraining when traffic conditions change (at $t=30$ s), which involves additional overhead and collisions. During this period, the performance of the underlying control system may deteriorate. For example, the control error (Fig. \ref{C_ce}) temporarily spikes to around $\epsilon=6.5$ m at $t=35$, at least until the agent converges to the new optimal policy and the performance stabilizes again.
In any case, this retraining is substantially faster than the initial training phase, since the agent only needs to adjust the scheduler for the HP AGVs -- rather than learning the task from scratch. 
Another drawback is represented by the large variance of the transmission delay and the possible outliers, as illustrated in Fig. \ref{C_network} (left), which is due to the exploratory behavior of the HYB agents. Nevertheless,
this effect does not propagate to the resulting control error, making the system~stable.

\section{Conclusions and Future Work}
\label{sec:conclusions}
In this work we considered an industrial environment where \glspl{agv} are teleoperated based on onboard sensor perception data generated and transmitted to a remote controller via a 5G NR network. 
We proposed a novel scheduling switching algorithm based on two RL agents, the SMA and the RMA, that adaptively select GBS and GFS based on real-time network conditions and the performance of the controller, measured in terms of the error between the optimal/planned trajectory and the actual trajectory of the AGVs. 
The proposed algorithm was integrated into a simulation framework that includes a Gazebo module to simulate the physics of the \glspl{agv}, a ROS 2 module for the implementation of the controller, and a network module to simulate the scheduler and evaluate network metrics such as \gls{e2e} delay and \gls{plr}.
Our results demonstrate that the switching algorithm can adapt the scheduling mode according to the current traffic regime in which the control system operates, unlike static 5G NR baselines that select the scheduling mode (GBS and GFS) a~priori.

As part of our future research, we plan to validate our framework in a proof-of-concept using commercial AGVs and a real 5G gNB implemented on an OAIBOX, based on the Open Air Interface (OAI) 5G NR protocol stack. Specifically, we will run experiments to measure the impact of the 5G communication network on the controller, isolating the effect of the scheduler implementation.

\bibliography{ref}{}
\bibliographystyle{IEEEtran}

\end{document}

%% file: acronyms.tex
\newacronym{quic}{QUIC}{Quick UDP Internet Connections}
\newacronym{3gpp}{3GPP}{3rd Generation Partnership Project}
\newacronym{adc}{ADC}{Analog to Digital Converter}
\newacronym{5g}{5G}{Fifth Generation}
\newacronym{5gaa}{5GAA}{5G Automotive Association}
\newacronym{aimd}{AIMD}{Additive Increase Multiplicative Decrease}
\newacronym{am}{AM}{Acknowledged Mode}
\newacronym{amc}{AMC}{Adaptive Modulation and Coding}
\newacronym{aqm}{AQM}{Active Queue Management}
\newacronym{awgn}{AGWN}{Additive White Gaussian Noise}
\newacronym{balia}{BALIA}{Balanced Link Adaptation}
\newacronym{bdp}{BDP}{Bandwidth-Delay Product}
\newacronym{bf}{BF}{Beamforming}
\newacronym{cc}{CC}{Congestion Control}
\newacronym{pdf}{PDF}{Probability Density Function}
\newacronym{cdf}{CDF}{Cumulative Distribution Function}
\newacronym{icdf}{Inverse CDF}{Inverse Cumulative Distribution Function}
\newacronym{c-v2x}{C-V2X}{Cellular Vehicle-To-Everything}
\newacronym{ci}{CI}{Close-in free space reference}
\newacronym{cn}{CN}{Core Network}
\newacronym{cqi}{CQI}{Channel Quality Information}
\newacronym{cp}{CP}{Control Plane}
\newacronym{csirs}{CSI-RS}{Channel State Information - Reference Signal}
\newacronym{d2d}{D2D}{Device-to-Device}
\newacronym{dc}{DC}{Dual Connectivity}
\newacronym{dce}{DCE}{Direct Code Execution}
\newacronym{dci}{DCI}{Downlink Control Information}
\newacronym{dl}{DL}{downlink}
\newacronym{dmr}{DMR}{Deadline Miss Ratio}
\newacronym{dmrs}{DMRS}{DeModulation Reference Signal}
\newacronym{dsrc}{DSRC}{Dedicated Short-Range Communication}
\newacronym{e2e}{E2E}{end-to-end}
\newacronym{ecn}{ECN}{Explicit Congestion Notification}
\newacronym{edf}{EDF}{Earliest Deadline First}
\newacronym{enb}{eNB}{evolved Node Base}
\newacronym{epc}{EPC}{Evolved Packet Core}
\newacronym{es}{ES}{Edge Server}
\newacronym{fdma}{FDMA}{Frequency Division Multiple Access}
\newacronym{fdd}{FDD}{Frequency Division Duplexing}
\newacronym[firstplural=Radio Access Technologies (RATs)]{rat}{RAT}{Radio Access Technology}
\newacronym{fs}{FS}{Fast Switching}
\newacronym{ftp}{FTP}{File Transfer Protocol}
\newacronym{gnb}{gNB}{Next Generation Node Base}
\newacronym{harq}{HARQ}{Hybrid Automatic Repeat reQuest}
\newacronym{hetnet}{HetNet}{Heterogeneous Network}
\newacronym{hh}{HH}{Hard Handover}
\newacronym{hol}{HOL}{Head-of-Line}
\newacronym{ia}{IA}{Initial Access}
\newacronym{imt}{IMT}{International Mobile Telecommunication}
\newacronym{iot}{IoT}{Internet of Things}
\newacronym{lidar}{LiDAR}{Light Detection and Ranging}
\newacronym{los}{LOS}{Line of Sight}
\newacronym{lte}{LTE}{Long Term Evolution}
\newacronym{m2m}{M2M}{Machine to Machine}
\newacronym{mac}{MAC}{Medium Access Control}
\newacronym{mc}{MC}{Multi-Connectivity}
\newacronym{mcs}{MCS}{Modulation and Coding Scheme}
\newacronym{mec}{MEC}{Mobile Edge Cloud}
\newacronym{mi}{MI}{Mutual Information}
\newacronym{mimo}{MIMO}{Multiple Input, Multiple Output}
\newacronym{mmwave}{mmWave}{millimeter wave}
\newacronym{ml}{ML}{machine learning}
\newacronym{mr}{MR}{Maximum Rate}
\newacronym{mss}{MSS}{Maximum Segment Size}
\newacronym{mtd}{MTD}{Machine-Type Device}
\newacronym{mtu}{MTU}{Maximum Transmission Unit}
\newacronym{nn}{NN}{Neural Network}
\newacronym{nsf}{NSF}{National Science Foundation}
\newacronym{nfv}{NFV}{Network Function Virtualization}
\newacronym{nlos}{NLOS}{Non Line of Sight}
\newacronym{nr}{NR}{New Radio}
\newacronym{ofdm}{OFDM}{Orthogonal Frequency Division Multiplexing}
\newacronym{pc}{PC}{Point Cloud}
\newacronym{pdcch}{PDCCH}{Physical Downlonk Control Channel}
\newacronym{pdcp}{PDCP}{Packet Data Convergence Protocol}
\newacronym{pdsch}{PDSCH}{Physical Downlink Shared Channel}
\newacronym{pdu}{PDU}{Packet Data Unit}
\newacronym{pf}{PF}{Proportional Fair}
\newacronym{pgw}{PGW}{Packet Gateway}
\newacronym{phy}{PHY}{Physical}
\newacronym{pbch}{PBCH}{Physical Broadcast Channel}
\newacronym[plural=\gls{mme}s,firstplural=Mobility Management Entities (MMEs)]{mme}{MME}{Mobility Management Entity}
\newacronym{prb}{PRB}{Physical Resource Block}
\newacronym{pss}{PSS}{Primary Synchronization Signal}
\newacronym{pucch}{PUCCH}{Physical Uplink Control Channel}
\newacronym{pusch}{PUSCH}{Physical Uplink Shared Channel}
\newacronym{qos}{QoS}{Quality of Service}
\newacronym{rach}{RACH}{Random Access Channel}
\newacronym{ran}{RAN}{Radio Access Network}
\newacronym{red}{RED}{Random Early Detection}
\newacronym{rf}{RF}{Radio Frequency}
\newacronym{rlc}{RLC}{Radio Link Control}
\newacronym{rlf}{RLF}{Radio Link Failure}
\newacronym{rrc}{RRC}{Radio Resource Control}
\newacronym{rrm}{RRM}{Radio Resource Management}
\newacronym{rr}{RR}{Round Robin}
\newacronym{rs}{RS}{Remote Server}
\newacronym{rsrp}{RSRP}{Reference Signal Received Power}
\newacronym{rss}{RSS}{Received Signal Strength}
\newacronym{rtt}{RTT}{Round Trip Time}
\newacronym{rw}{RW}{Receive Window}
\newacronym{rx}{RX}{Receiver}
\newacronym{sa}{SA}{standalone}
\newacronym{sack}{SACK}{Selective Acknowledgment}
\newacronym{sap}{SAP}{Service Access Point}
\newacronym{sch}{SCH}{Secondary Cell Handover}
\newacronym{scoot}{SCOOT}{Split Cycle Offset Optimization Technique}
\newacronym{sdma}{SDMA}{Spatial Division Multiple Access}
\newacronym{sinr}{SINR}{Signal to Interference plus Noise Ratio}
\newacronym{sm}{SM}{Saturation Mode}
\newacronym{snr}{SNR}{Signal to Noise Ratio}
\newacronym{son}{SON}{Self-Organizing Network}
\newacronym{ss}{SS}{Synchronization Signal}
\newacronym{srs}{SRS}{Sounding Reference Signal}
\newacronym{sss}{SSS}{Secondary Synchronization Signal}
\newacronym{tb}{TB}{Transport Block}
\newacronym{tcp}{TCP}{Transmission Control Protocol}
\newacronym{udp}{UDP}{User Datagram Protocol}
\newacronym{fr1}{FR1}{Frequency Range 1}
\newacronym{fr2}{FR2}{Frequency Range 2}
\newacronym{tdd}{TDD}{Time Division Duplexing}
\newacronym{tdma}{TDMA}{Time Division Multiple Access}
\newacronym{tfl}{TfL}{Transport for London}
\newacronym{thz}{THz}{Terahertz}
\newacronym{tm}{TM}{Transparent Mode}
\newacronym{trp}{TRP}{Transmitter Receiver Pair}
\newacronym{tti}{TTI}{Transmission Time Interval}
\newacronym{ttt}{TTT}{Time-to-Trigger}
\newacronym{tx}{TX}{Transmitter}
\newacronym{ue}{UE}{User Equipment}
\newacronym{ul}{UL}{uplink}
\newacronym{uml}{UML}{Unified Modeling Language}
\newacronym{um}{UM}{Unacknowledged Mode}
\newacronym{utc}{UTC}{Urban Traffic Control}
\newacronym{v2v}{V2V}{Vehicle-to-Vehicle}
\newacronym{vm}{VM}{Virtual Machine}
\newacronym{rsrq}{RSRQ}{Reference Signal Received Quality}
\newacronym{rssi}{RSSI}{Received Signal Strength Indicator}
\newacronym{crs}{CRS}{Cell Reference Signal}
\newacronym{comp}{CoMP}{Coordinated Multi-Point}
\newacronym{cran}{C-RAN}{Cloud \acrlong{ran}}
\newacronym{ca}{CA}{Carrier Aggregation}
\newacronym{cco}{CC}{Carrier Component}
\newacronym{nsa}{NSA}{Non Stand Alone}
\newacronym{embb}{eMBB}{Enhanced Mobility Broadband}
\newacronym{bsr}{BSR}{Buffer Status Report}
\newacronym{srb}{SRB}{Service Radio Bearer}
\newacronym{scm}{SCM}{Spatial Channel Model}
\newacronym{sctp}{SCTP}{Stream Control Transmission Protocol}
\newacronym{mptcp}{MPTCP}{Multi-path TCP}
\newacronym{ietf}{IETF}{Internet Engineering Task Force}
\newacronym{os}{OS}{Operating System}
\newacronym{tls}{TLS}{Transport Layer Security}
\newacronym{rfc}{RFC}{Request for Comments}
\newacronym{http}{HTTP}{HyperText Transfer Protocol}
\newacronym{nat}{NAT}{Network Address Translation}
\newacronym{api}{API}{Application Programming Interface}
\newacronym{rto}{RTO}{Retransmission Timeout}
\newacronym{psc}{PSC}{Public Safety Communication}
\newacronym{rpgm}{RPGM}{Reference Point Group Mobility}
\newacronym{ic}{IC}{Incident Command}
\newacronym{rsu}{RSU}{Road Side Unit}
\newacronym{uav}{UAV}{Unmanned Aerial Vehicle}
\newacronym{usa}{U.S.}{United States}
\newacronym{vr}{VR}{Virtual Reality}
\newacronym{iab}{IAB}{Integrated Access and Backhaul}
\newacronym{wlan}{WLAN}{Wireless Local Area Network}
\newacronym{cots}{COTS}{Commercial Off-the-Shelf}
\newacronym{fpga}{FPGA}{Field Programmable Gate Array}
\newacronym{rcn}{RCN}{Research Coordination Network}
\newacronym{abg}{ABG}{Alpha-Beta-Gamma}
\newacronym{fi}{FI}{Floating Intercept}
\newacronym{uas}{UAS}{Unmanned Aerial System}
\newacronym{gps}{GPS}{Global Positioning System}
\newacronym{a2g}{A2G}{air-to-ground}
\newacronym{a2a}{A2A}{air-to-air}
\newacronym{uma}{UMa}{Urban Macro}
\newacronym{umi}{UMi}{Urban Micro}
\newacronym{upa}{UPA}{Uniform Planar Array}
\newacronym{inoo}{InOo}{Indoor Open Office}
\newacronym{ple}{PLE}{path loss exponent}
\newacronym{aoa}{AoA}{Angle of Arrival}
\newacronym{aod}{AoD}{Angle of Departure}
\newacronym{toa}{ToA}{Time of Arrival}
\newacronym{mpc}{MPC}{Multi-path Component}
\newacronym{cir}{CIR}{Channel Impulse Response}
\newacronym{rt}{RT}{Ray-tracing}
\newacronym{tc}{TC}{Time Cluster}
\newacronym{sl}{SL}{Spatial Lobe}
\newacronym{svd}{SVD}{Singular Value Decomposition}
\newacronym{6g}{6G}{Sixth Generation}
\newacronym{ns3}{ns-3}{Network Simulator 3}
\newacronym{fsc}{FS}{Fully Stochastic}
\newacronym{hbc}{HB}{Hybrid}
\newacronym{hpbw}{HPBW}{Half Power Beamwidth}
\newacronym{hsc}{HSC}{Hybrid Semantic Compression}
\newacronym{prr}{PRR}{Packet Receipt Rate}
\newacronym{v2x}{V2X}{Vehicle-To-Everything}

\newacronym{ai}{AI}{artificial intelligence}

\newacronym{pqos}{PQoS}{Predictive Quality of Service}
\newacronym{rl}{RL}{Reinforcement Learning}
\newacronym{marl}{MARL}{Multi-Agent Reinforcement Learning}
\newacronym{mdp}{MDP}{Markov Decision Process}
\newacronym{pomdp}{POMDP}{Partially Observable MDP}
\newacronym{dec-pomdp}{Dec-POMDP}{Decentralized POMDP}
\newacronym{fl}{FL}{federated learning}
\newacronym{sgd}{SGD}{Stochastic Gradient Descent}
\newacronym{ddqn}{DDQN}{Double Deep Q-Network}
\newacronym{dql}{DQL}{Double Q-Learning}
\newacronym{td}{TD}{teleoperated driving}
\newacronym{map}{mAP}{mean Average Precision}
\newacronym{kpi}{KPI}{Key Performance Indicator}
\newacronym{mab}{MAB}{Multi-Armed Bandit}
\newacronym{dsarsa}{DSARSA}{Deep SARSA}
\newacronym{sarsa}{SARSA}{State–Action–Reward–State–Action}
\newacronym{qoe}{QoE}{Quality of Experience}
\newacronym{ppo}{PPO}{Proximal Policy Optimization}
\newacronym{trpo}{TRPO}{Trust Region Policy Optimization}
\newacronym{gae}{GAE}{Generalized Advantage Estimation}
\newacronym{ctde}{CTDE}{centralized training with decentralized execution}
\newacronym{ippo}{IPPO}{Independent PPO}
\newacronym{mappo}{MAPPO}{Multi-Agent PPO}
\newacronym{pa}{PA}{Proportional Allocation}
\newacronym{ga}{GA}{Greedy Allocation}
\newacronym{drl}{DRL}{Deep Reinforcement Learning}
\newacronym{urllc}{URLLC}{Ultra-Reliable Low Latency Communication}

\newacronym{iiot}{IIoT}{Industrial Internet of Things}
\newacronym{agv}{AGV}{Automated Guided Vehicle}
\newacronym{cm}{C/M}{Controller/Master}
\newacronym{soa}{SoA}{State-of-the-Art}
\newacronym{snpn}{SNPN}{Standalone Non-Public Network}
\newacronym{pninpn}{PNI-NPN}{Public Network Interface Non-Public Network}
\newacronym{su}{SU}{Scheduling Unit}
\newacronym{na}{NA}{Neural Agent}
\newacronym{ucba}{UCB-A}{UCB Agent}
\newacronym{tsa}{TS-A}{TS Agent}
\newacronym{ucb}{UCB}{Upper Confidence Bound}
\newacronym{ts}{TS}{Thompson Sampling}
\newacronym{nlts}{NLTS}{Neural Linear Thompson Sampling}
\newacronym{inf}{InF}{Indoor Factory}
\newacronym{infsl}{InF-SL}{Indoor Factory - Sparse Clutter, Low BS}
\newacronym{infdl}{InF-DL}{Indoor Factory - Dense Clutter, Low BS}
\newacronym{infsh}{InF-SH}{Indoor Factory - Sparse Clutter, High BS}
\newacronym{infdh}{InF-DH}{Indoor Factory - Dense Clutter, High BS}
\newacronym{us}{US}{Uplink Scheduler}
\newacronym{dnn}{DNN}{Deep Neural Network}
\newacronym{das}{DAS}{Distributed Antenna System}
\newacronym{rb}{RB}{Resource Block}
\newacronym{5gacia}{5G-ACIA}{5G Alliance for Connected Industries and Automation}
\newacronym{cnn}{CNN}{Convolutional Neural Network}
\newacronym{aipm}{AIPM}{Artificial Intelligence Program Manager}
\newacronym{fci}{FCI}{Feedback Control Information}
\newacronym{prach}{PRACH}{Physical Random Access Channel}
\newacronym{coreset}{CORESET}{Control Resource Set}
\newacronym{cmab}{CMAB}{Contextual Multi-Armed Bandit}
\newacronym{maccmab}{MA-CC-MAB}{Multi-Agent Contextual Combinatorial Multi-Armed Bandit}
\newacronym{hcus}{HCUS}{Hybrid Centralized Uplink Scheduler}
\newacronym{dcnlts}{DC-NLTS}{Distributed Combinatorial Neural Linear Thompson Sampling}
\newacronym{sct}{SCT}{Scheduling Control Type}
\newacronym{lts}{LTS}{Linear Thompson Sampling}

\newacronym{ssps}{SSPS}{smart semi-persistent scheduler}
\newacronym{asps}{ASPS}{adaptive semi-persistent scheduler}

\newacronym{jcc}{JCC}{Joint Communication and Control}
\newacronym{ccd}{CCD}{Charge Coupled Device}
\newacronym{rfid}{RFID}{Radio Frequency Identification}
\newacronym{ra}{RA}{Random Access}
\newacronym{disnets}{DISNETS}{Distributed Neural Linear Thompson Sampling}
\newacronym{gbs}{GBS}{Grant-Based Scheduling}
\newacronym{gfs}{GFS}{Grant-Free Scheduling}
\newacronym{sma}{SMA}{Scheduling Management Agent}
\newacronym{rma}{RMA}{Resource Management Agent}
\newacronym{pcr}{PCR}{Packet Collision Rate}
\newacronym{oai}{OAI}{Open Air Interface}
\newacronym{slam}{SLAM}{Simultaneous Localization and Mapping }
\newacronym{amcl}{AMCL}{Adaptive Monte Carlo Localization}
\newacronym{mse}{MSE}{Mean Squared Error}
\newacronym{plr}{PLR}{Packet Loss Rate}
\newacronym{ros 2}{ROS 2}{Robot Operating System 2}

%% file: plots/C_r.tex
\pgfplotsset{
tick label style={font=\footnotesize},
label style={font=\footnotesize},
legend  style={font=\footnotesize}
}

\begin{tikzpicture}

\definecolor{darkgray176}{RGB}{176,176,176}
\definecolor{peru22412844}{RGB}{255,127,14}
\definecolor{seagreen5814558}{RGB}{44,160,44}
\definecolor{lightgray204}{RGB}{204,204,204}
\definecolor{steelblue49115161}{RGB}{31,119,180}
\definecolor{darkslategray66}{RGB}{66,66,66}
\definecolor{peru22412844}{RGB}{224,128,44}
\definecolor{seagreen5814558}{RGB}{58,145,58}
\definecolor{steelblue49115161}{RGB}{49,115,161}

\begin{groupplot}[
    group style={
        group size=1 by 2, 
        vertical sep=1.1cm, 
    },
    width=0.95\columnwidth, 
    height=0.45\columnwidth 
]

\nextgroupplot[
legend style={at={(0.5,1.3)},
anchor=north,legend columns=6},
tick align=outside,
tick pos=left,
x grid style={darkgray176},
xlabel={Step (Time [s])},
xmajorgrids,
xmin=0, xmax=83.32,
xminorgrids,
xtick style={color=black},
xtick={0,20.83, 41.66, 62.49,83.32},
xticklabels={0 (0),420 (15),840 (30),1260 (45), 1680 (60)},
y grid style={darkgray176},
ylabel={Reward},
ymajorgrids,
ymin=-50, ymax=0,
yminorgrids,
ytick style={color=black}
]

\addlegendimage{area legend, draw=black, fill=steelblue49115161}
\addlegendentry{HYB}
\addlegendimage{area legend, draw=black, fill=peru22412844}
\addlegendentry{GFS}
\addlegendimage{area legend, draw=black, fill=seagreen5814558}
\addlegendentry{GBS}

\addlegendimage{area legend, draw=black}
\addlegendentry{ALL}
\addlegendimage{area legend, postaction={pattern=north east lines}, draw=black}
\addlegendentry{HP}
\addlegendimage{area legend, postaction={pattern=dots}, draw=black}
\addlegendentry{LP}

\path [draw=steelblue49115161, fill=steelblue49115161, opacity=0.2]
(axis cs:0,-26.2429626151013)
--(axis cs:0,-42.7876130406493)
--(axis cs:1,-38.1371255886647)
--(axis cs:2,-20.221049653929)
--(axis cs:3,-27.5797155721681)
--(axis cs:4,-35.4637546697646)
--(axis cs:5,-18.6686567475518)
--(axis cs:6,-20.6961108771601)
--(axis cs:7,-24.6258815337969)
--(axis cs:8,-28.8082127742655)
--(axis cs:9,-24.7696099687255)
--(axis cs:10,-18.3336598229348)
--(axis cs:11,-18.0922758979128)
--(axis cs:12,-26.8668199021918)
--(axis cs:13,-29.1716693569429)
--(axis cs:14,-22.1804792661979)
--(axis cs:15,-18.6108236236753)
--(axis cs:16,-18.6837853495635)
--(axis cs:17,-10.8125124818415)
--(axis cs:18,-25.2000548357678)
--(axis cs:19,-10.4664214027869)
--(axis cs:20,-19.3509378598621)
--(axis cs:21,-15.9643400967218)
--(axis cs:22,-10.3725665967404)
--(axis cs:23,-21.5487740530011)
--(axis cs:24,-25.2599020268208)
--(axis cs:25,-9.42777551595096)
--(axis cs:26,-9.12923130863276)
--(axis cs:27,-9.22870918173461)
--(axis cs:28,-15.0269697663468)
--(axis cs:29,-9.34036114403514)
--(axis cs:30,-18.9536277154453)
--(axis cs:31,-9.3808642761122)
--(axis cs:32,-18.6714176090446)
--(axis cs:33,-18.9466098241578)
--(axis cs:34,-18.7890932158808)
--(axis cs:35,-18.5968966737194)
--(axis cs:36,-14.8336197266192)
--(axis cs:37,-15.4592506662006)
--(axis cs:38,-25.5164982041977)
--(axis cs:39,-9.44903952415564)
--(axis cs:40,-15.144642108107)
--(axis cs:41,-15.111763058105)
--(axis cs:42,-29.358047453109)
--(axis cs:43,-19.5662483205402)
--(axis cs:44,-31.1809614971439)
--(axis cs:45,-29.1138277424883)
--(axis cs:46,-27.1850404771024)
--(axis cs:47,-27.0764390500584)
--(axis cs:48,-34.0035633737402)
--(axis cs:49,-27.4070851188407)
--(axis cs:50,-27.6477676191594)
--(axis cs:51,-31.6642923487385)
--(axis cs:52,-24.1066482957267)
--(axis cs:53,-29.1629407062163)
--(axis cs:54,-29.0893241669858)
--(axis cs:55,-29.1098664487175)
--(axis cs:56,-29.6515126103606)
--(axis cs:57,-33.9205662540792)
--(axis cs:58,-26.8646402978779)
--(axis cs:59,-31.5839876670434)
--(axis cs:60,-34.1829646086376)
--(axis cs:61,-33.634657868052)
--(axis cs:62,-35.6449024656745)
--(axis cs:63,-21.8947625807471)
--(axis cs:64,-27.022533479727)
--(axis cs:65,-29.1757326701873)
--(axis cs:66,-24.6515771111351)
--(axis cs:67,-29.4332878231449)
--(axis cs:68,-29.0456633160874)
--(axis cs:69,-35.8979568058815)
--(axis cs:70,-29.8348199879771)
--(axis cs:71,-24.8656363935857)
--(axis cs:72,-29.077081366441)
--(axis cs:73,-28.0693818149593)
--(axis cs:74,-24.9615756346492)
--(axis cs:75,-29.0197883590543)
--(axis cs:76,-28.8886399146212)
--(axis cs:77,-26.5270992550448)
--(axis cs:78,-33.9770635146403)
--(axis cs:79,-31.3287340531)
--(axis cs:80,-24.3340636034096)
--(axis cs:81,-29.1345062018941)
--(axis cs:82,-31.1888710483303)
--(axis cs:83,-31.5125799091663)
--(axis cs:83,-14.3343616979811)
--(axis cs:83,-14.3343616979811)
--(axis cs:82,-14.4684350619815)
--(axis cs:81,-11.9992867867121)
--(axis cs:80,-9.09498056467483)
--(axis cs:79,-14.1998533799129)
--(axis cs:78,-16.0894180207657)
--(axis cs:77,-11.1603783776106)
--(axis cs:76,-12.0709336278352)
--(axis cs:75,-12.3452174519349)
--(axis cs:74,-10.1654976590536)
--(axis cs:73,-11.953654795927)
--(axis cs:72,-12.3081396152633)
--(axis cs:71,-10.234594320568)
--(axis cs:70,-13.6364413281165)
--(axis cs:69,-18.2962705745986)
--(axis cs:68,-12.578522873128)
--(axis cs:67,-12.6228144957473)
--(axis cs:66,-9.7424668387023)
--(axis cs:65,-13.2641456761848)
--(axis cs:64,-11.5672032980329)
--(axis cs:63,-9.23272810623507)
--(axis cs:62,-17.8016398603124)
--(axis cs:61,-16.3856497905051)
--(axis cs:60,-16.0391234719127)
--(axis cs:59,-14.5548988554994)
--(axis cs:58,-10.991451303689)
--(axis cs:57,-16.6018366199186)
--(axis cs:56,-12.0958262087315)
--(axis cs:55,-12.1706914883601)
--(axis cs:54,-13.7748911265923)
--(axis cs:53,-12.2312351328458)
--(axis cs:52,-9.4227992351367)
--(axis cs:51,-14.7145089914208)
--(axis cs:50,-12.3474700542951)
--(axis cs:49,-11.3666528519756)
--(axis cs:48,-15.6284818185509)
--(axis cs:47,-11.1191805165036)
--(axis cs:46,-12.0329924948935)
--(axis cs:45,-12.3245698522292)
--(axis cs:44,-14.0454026771879)
--(axis cs:43,-7.09535286060278)
--(axis cs:42,-11.8618363820708)
--(axis cs:41,-7.75454226078306)
--(axis cs:40,-7.68750921739864)
--(axis cs:39,-7.27796056402909)
--(axis cs:38,-10.4277134635024)
--(axis cs:37,-7.86020831758079)
--(axis cs:36,-7.59030454730901)
--(axis cs:35,-8.22797837965193)
--(axis cs:34,-8.29553969209956)
--(axis cs:33,-8.14713381052096)
--(axis cs:32,-8.1305670144287)
--(axis cs:31,-7.86921650571195)
--(axis cs:30,-8.40815530834065)
--(axis cs:29,-8.34129926838128)
--(axis cs:28,-8.28577091508529)
--(axis cs:27,-8.22366004532573)
--(axis cs:26,-7.9849315687747)
--(axis cs:25,-8.07557674732599)
--(axis cs:24,-11.0368478478198)
--(axis cs:23,-9.31729619191372)
--(axis cs:22,-8.31727889597122)
--(axis cs:21,-8.58227338802013)
--(axis cs:20,-8.86803824353648)
--(axis cs:19,-8.09937325205332)
--(axis cs:18,-10.7261757583121)
--(axis cs:17,-7.77516958565729)
--(axis cs:16,-7.67261920184664)
--(axis cs:15,-7.50055602802005)
--(axis cs:14,-8.004762243862)
--(axis cs:13,-12.0281485548029)
--(axis cs:12,-10.6156125961255)
--(axis cs:11,-7.23365452891053)
--(axis cs:10,-7.58523674887976)
--(axis cs:9,-10.0786462076362)
--(axis cs:8,-11.9373992851113)
--(axis cs:7,-9.47469119072509)
--(axis cs:6,-7.65646676606709)
--(axis cs:5,-7.96618418515895)
--(axis cs:4,-16.8341530433676)
--(axis cs:3,-12.7429560765993)
--(axis cs:2,-9.92445781454276)
--(axis cs:1,-20.8137864717651)
--(axis cs:0,-26.2429626151013)
--cycle;

\path [draw=peru22412844, fill=peru22412844, opacity=0.2]
(axis cs:0,-35.5486830933272)
--(axis cs:0,-48.5866644485571)
--(axis cs:1,-45.7515650537151)
--(axis cs:2,-39.6217185370982)
--(axis cs:3,-42.0453937689318)
--(axis cs:4,-45.7904155672818)
--(axis cs:5,-45.8129775143275)
--(axis cs:6,-43.7009892499844)
--(axis cs:7,-47.7497628534575)
--(axis cs:8,-43.7282572225915)
--(axis cs:9,-45.8419968658751)
--(axis cs:10,-45.6823297996727)
--(axis cs:11,-45.6775461086782)
--(axis cs:12,-45.8822667930441)
--(axis cs:13,-45.7382562689999)
--(axis cs:14,-45.6830436220953)
--(axis cs:15,-43.8035007197029)
--(axis cs:16,-45.6616631219908)
--(axis cs:17,-45.7666114817167)
--(axis cs:18,-44.2089284221156)
--(axis cs:19,-45.6822565539228)
--(axis cs:20,-43.8899805353798)
--(axis cs:21,-40.2928966732781)
--(axis cs:22,-45.8258701068324)
--(axis cs:23,-45.8762963278679)
--(axis cs:24,-43.684180383016)
--(axis cs:25,-39.219087179695)
--(axis cs:26,-43.632451081216)
--(axis cs:27,-43.4025802972659)
--(axis cs:28,-48.3646272758704)
--(axis cs:29,-43.9850432262392)
--(axis cs:30,-44.253865565542)
--(axis cs:31,-44.2440025993437)
--(axis cs:32,-42.6424266841107)
--(axis cs:33,-42.913744390667)
--(axis cs:34,-46.5434329080087)
--(axis cs:35,-43.794167124083)
--(axis cs:36,-44.6519684059884)
--(axis cs:37,-45.8356267577973)
--(axis cs:38,-44.8743616622452)
--(axis cs:39,-45.5163408684454)
--(axis cs:40,-46.236462747356)
--(axis cs:41,-45.9675593046089)
--(axis cs:42,-42.846197903225)
--(axis cs:43,-39.9917179073622)
--(axis cs:44,-40.77271588067)
--(axis cs:45,-40.4191017820702)
--(axis cs:46,-39.6967512201922)
--(axis cs:47,-42.2342606459096)
--(axis cs:48,-40.0131360693043)
--(axis cs:49,-40.3834077219693)
--(axis cs:50,-40.2188193147002)
--(axis cs:51,-43.8456905048163)
--(axis cs:52,-39.8313422283756)
--(axis cs:53,-39.7192382411493)
--(axis cs:54,-40.9952342396223)
--(axis cs:55,-40.4186727719992)
--(axis cs:56,-37.9962918615272)
--(axis cs:57,-40.1087076278874)
--(axis cs:58,-37.5671513541194)
--(axis cs:59,-39.1591834054792)
--(axis cs:60,-39.4386966096461)
--(axis cs:61,-37.3278470897978)
--(axis cs:62,-37.1163224825106)
--(axis cs:63,-39.1512943334356)
--(axis cs:64,-36.8898450606599)
--(axis cs:65,-36.851962451765)
--(axis cs:66,-37.0006562526704)
--(axis cs:67,-38.6987467522543)
--(axis cs:68,-39.4635661822394)
--(axis cs:69,-39.4510122155103)
--(axis cs:70,-37.4129602219564)
--(axis cs:71,-37.3404196483007)
--(axis cs:72,-37.4918724412223)
--(axis cs:73,-37.5399764666637)
--(axis cs:74,-37.566665821804)
--(axis cs:75,-37.4804626248955)
--(axis cs:76,-39.4460430161695)
--(axis cs:77,-37.4698575115618)
--(axis cs:78,-37.3189136934582)
--(axis cs:79,-36.9947042611647)
--(axis cs:80,-39.0990161218893)
--(axis cs:81,-38.8974897075566)
--(axis cs:82,-39.1503773124092)
--(axis cs:83,-38.7095306681221)
--(axis cs:83,-17.5385920209689)
--(axis cs:83,-17.5385920209689)
--(axis cs:82,-21.1342874201763)
--(axis cs:81,-18.8115074358778)
--(axis cs:80,-21.1066357092029)
--(axis cs:79,-18.7655295216523)
--(axis cs:78,-19.1321910732774)
--(axis cs:77,-18.1408139985132)
--(axis cs:76,-21.0900875384113)
--(axis cs:75,-19.5409987838925)
--(axis cs:74,-19.8434286743786)
--(axis cs:73,-18.9693143571608)
--(axis cs:72,-19.9334945889406)
--(axis cs:71,-19.6947849174322)
--(axis cs:70,-19.6572915472647)
--(axis cs:69,-21.7365233986433)
--(axis cs:68,-21.310689337157)
--(axis cs:67,-19.1661442100728)
--(axis cs:66,-18.9610999736074)
--(axis cs:65,-17.0510518181201)
--(axis cs:64,-19.0298160278376)
--(axis cs:63,-21.5754224275906)
--(axis cs:62,-19.6233134905757)
--(axis cs:61,-19.7723147012516)
--(axis cs:60,-22.1302120855337)
--(axis cs:59,-20.1700974221973)
--(axis cs:58,-19.9561998845652)
--(axis cs:57,-22.6937712754166)
--(axis cs:56,-20.2872838048761)
--(axis cs:55,-23.4754114510562)
--(axis cs:54,-24.0353849144338)
--(axis cs:53,-22.7631845929886)
--(axis cs:52,-23.5772385935267)
--(axis cs:51,-27.7959241701618)
--(axis cs:50,-23.1670555817071)
--(axis cs:49,-23.8060976766004)
--(axis cs:48,-24.0708609870499)
--(axis cs:47,-25.7084782346273)
--(axis cs:46,-23.9028340348653)
--(axis cs:45,-22.9409483685123)
--(axis cs:44,-23.0776033610561)
--(axis cs:43,-23.2179746017162)
--(axis cs:42,-26.3314303272445)
--(axis cs:41,-29.4914570346031)
--(axis cs:40,-30.9560336631905)
--(axis cs:39,-30.9383924006048)
--(axis cs:38,-30.3420665688622)
--(axis cs:37,-31.3537437782724)
--(axis cs:36,-29.8715353354847)
--(axis cs:35,-27.7511297650247)
--(axis cs:34,-30.1391140383332)
--(axis cs:33,-25.8608739395747)
--(axis cs:32,-25.9330164979822)
--(axis cs:31,-28.0886291670147)
--(axis cs:30,-29.063409419152)
--(axis cs:29,-27.3092378343384)
--(axis cs:28,-35.3961950864687)
--(axis cs:27,-28.2331296586379)
--(axis cs:26,-28.8468612734754)
--(axis cs:25,-22.6880499452994)
--(axis cs:24,-26.8588480373939)
--(axis cs:23,-29.1212318380615)
--(axis cs:22,-29.3263695488593)
--(axis cs:21,-23.4820170624374)
--(axis cs:20,-27.2183184321649)
--(axis cs:19,-29.0055368297716)
--(axis cs:18,-27.0855580389739)
--(axis cs:17,-28.7146979657735)
--(axis cs:16,-28.4905487538067)
--(axis cs:15,-28.6051257467436)
--(axis cs:14,-28.2133709189581)
--(axis cs:13,-28.7620848206392)
--(axis cs:12,-28.5901671045375)
--(axis cs:11,-28.7186225966181)
--(axis cs:10,-28.7829793733386)
--(axis cs:9,-28.4858131725321)
--(axis cs:8,-28.4140351893536)
--(axis cs:7,-30.3325797407764)
--(axis cs:6,-26.3853384111336)
--(axis cs:5,-28.8601467868777)
--(axis cs:4,-29.3169743599343)
--(axis cs:3,-25.3703842243033)
--(axis cs:2,-21.9704518828691)
--(axis cs:1,-29.4304144037217)
--(axis cs:0,-35.5486830933272)
--cycle;

\path [draw=seagreen5814558, fill=seagreen5814558, opacity=0.2]
(axis cs:0,-13.7611523022516)
--(axis cs:0,-28.8202285798969)
--(axis cs:1,-15.5069496034318)
--(axis cs:2,-9.9303633526466)
--(axis cs:3,-9.67046251329541)
--(axis cs:4,-8.76848172691359)
--(axis cs:5,-8.31145032122187)
--(axis cs:6,-7.98369116625979)
--(axis cs:7,-7.93255364001256)
--(axis cs:8,-8.35142142829687)
--(axis cs:9,-8.79428108637198)
--(axis cs:10,-9.20716179612081)
--(axis cs:11,-8.84376970427764)
--(axis cs:12,-8.85265907891332)
--(axis cs:13,-8.89038319560037)
--(axis cs:14,-8.77661884247057)
--(axis cs:15,-9.18708321157781)
--(axis cs:16,-9.49951326002346)
--(axis cs:17,-10.0979921460516)
--(axis cs:18,-10.1445715166646)
--(axis cs:19,-10.541318343118)
--(axis cs:20,-10.8134425940926)
--(axis cs:21,-10.5618484661263)
--(axis cs:22,-10.449931665433)
--(axis cs:23,-10.2523539860578)
--(axis cs:24,-10.1481772232004)
--(axis cs:25,-9.66977947367209)
--(axis cs:26,-9.62068860234878)
--(axis cs:27,-9.59891269833706)
--(axis cs:28,-9.51023818358206)
--(axis cs:29,-9.5626931752076)
--(axis cs:30,-9.75053123101871)
--(axis cs:31,-9.91213980902607)
--(axis cs:32,-9.32096854377856)
--(axis cs:33,-9.47151655194054)
--(axis cs:34,-9.38742111993107)
--(axis cs:35,-9.26619968433932)
--(axis cs:36,-9.50410857233985)
--(axis cs:37,-9.73911210962442)
--(axis cs:38,-10.0653271859735)
--(axis cs:39,-9.78428785924852)
--(axis cs:40,-9.86165036992737)
--(axis cs:41,-9.76629778476967)
--(axis cs:42,-33.8630793075388)
--(axis cs:43,-37.6253600328391)
--(axis cs:44,-37.57406115255)
--(axis cs:45,-37.5332473590738)
--(axis cs:46,-35.1327034575767)
--(axis cs:47,-35.996080082548)
--(axis cs:48,-35.7820283804728)
--(axis cs:49,-34.3856191205308)
--(axis cs:50,-34.3637532704704)
--(axis cs:51,-37.8365353241657)
--(axis cs:52,-34.240413352896)
--(axis cs:53,-29.9474608535037)
--(axis cs:54,-35.35287666854)
--(axis cs:55,-35.4105951251069)
--(axis cs:56,-34.1199726307541)
--(axis cs:57,-37.3893048857763)
--(axis cs:58,-37.568907224524)
--(axis cs:59,-36.8248324102862)
--(axis cs:60,-33.5998334373361)
--(axis cs:61,-37.7319879948878)
--(axis cs:62,-34.1018096712187)
--(axis cs:63,-31.3554189939362)
--(axis cs:64,-35.5567271297577)
--(axis cs:65,-37.8680235319212)
--(axis cs:66,-37.2647971995712)
--(axis cs:67,-36.8288860858995)
--(axis cs:68,-35.8017636829014)
--(axis cs:69,-37.6997632443752)
--(axis cs:70,-33.3622863883406)
--(axis cs:71,-33.3214199894152)
--(axis cs:72,-37.5459631094767)
--(axis cs:73,-37.4896996864936)
--(axis cs:74,-31.8087786303889)
--(axis cs:75,-37.4324831778865)
--(axis cs:76,-39.3303217970267)
--(axis cs:77,-35.5788168151833)
--(axis cs:78,-37.7144566359445)
--(axis cs:79,-37.7666201100741)
--(axis cs:80,-36.0796605043615)
--(axis cs:81,-37.9143537545099)
--(axis cs:82,-37.9279684498367)
--(axis cs:83,-38.3391250214066)
--(axis cs:83,-20.4975864147084)
--(axis cs:83,-20.4975864147084)
--(axis cs:82,-20.9398987355851)
--(axis cs:81,-20.8823746064983)
--(axis cs:80,-18.746669048023)
--(axis cs:79,-20.8028162441257)
--(axis cs:78,-20.4014335480395)
--(axis cs:77,-18.1694805949853)
--(axis cs:76,-20.3612535702413)
--(axis cs:75,-18.6977981066914)
--(axis cs:74,-14.9219520141005)
--(axis cs:73,-18.678904559523)
--(axis cs:72,-20.6055310273361)
--(axis cs:71,-16.1464102563031)
--(axis cs:70,-16.2174108504424)
--(axis cs:69,-20.9467475464373)
--(axis cs:68,-18.0992131028346)
--(axis cs:67,-18.2733661696449)
--(axis cs:66,-17.9928828915781)
--(axis cs:65,-20.1041261816636)
--(axis cs:64,-17.8500390758658)
--(axis cs:63,-14.9271847810462)
--(axis cs:62,-16.2461477250808)
--(axis cs:61,-20.2910526633159)
--(axis cs:60,-16.3047525948672)
--(axis cs:59,-17.0864641568055)
--(axis cs:58,-19.0272382406262)
--(axis cs:57,-18.2631860009912)
--(axis cs:56,-16.256905193489)
--(axis cs:55,-17.7895697971425)
--(axis cs:54,-17.9929251283041)
--(axis cs:53,-12.5179098582403)
--(axis cs:52,-17.1395308014455)
--(axis cs:51,-20.6685277271422)
--(axis cs:50,-17.5396328777228)
--(axis cs:49,-17.5078819803419)
--(axis cs:48,-18.7030094725457)
--(axis cs:47,-18.6801016958267)
--(axis cs:46,-16.3935999077716)
--(axis cs:45,-20.5750820889605)
--(axis cs:44,-20.4688452578266)
--(axis cs:43,-20.6543489051839)
--(axis cs:42,-16.6097561499194)
--(axis cs:41,-7.76510763594072)
--(axis cs:40,-7.71579512413987)
--(axis cs:39,-7.56016610358521)
--(axis cs:38,-7.93931804594515)
--(axis cs:37,-7.86321680720218)
--(axis cs:36,-7.77683984179919)
--(axis cs:35,-7.64690133790846)
--(axis cs:34,-7.74750501980289)
--(axis cs:33,-7.96412032458522)
--(axis cs:32,-7.94676155861282)
--(axis cs:31,-8.37615818080071)
--(axis cs:30,-8.4761403759053)
--(axis cs:29,-8.65422281446906)
--(axis cs:28,-8.50939814828945)
--(axis cs:27,-8.56132582247324)
--(axis cs:26,-8.36127322376292)
--(axis cs:25,-8.29622163159675)
--(axis cs:24,-8.74613992044329)
--(axis cs:23,-8.82453107629584)
--(axis cs:22,-8.7358394582757)
--(axis cs:21,-8.6052398213433)
--(axis cs:20,-8.61486577677218)
--(axis cs:19,-8.46217483656806)
--(axis cs:18,-8.06204215073127)
--(axis cs:17,-8.11903317339533)
--(axis cs:16,-7.79448440731373)
--(axis cs:15,-7.5422760800802)
--(axis cs:14,-7.42818586961633)
--(axis cs:13,-7.63095828047921)
--(axis cs:12,-7.62038958087471)
--(axis cs:11,-7.43264873297882)
--(axis cs:10,-7.56105853332597)
--(axis cs:9,-7.40235089955329)
--(axis cs:8,-7.17128320522504)
--(axis cs:7,-7.02708747330735)
--(axis cs:6,-7.25909766893745)
--(axis cs:5,-7.56317782069978)
--(axis cs:4,-8.00312333110398)
--(axis cs:3,-8.70945650595532)
--(axis cs:2,-8.81077063972648)
--(axis cs:1,-8.64054690493158)
--(axis cs:0,-13.7611523022516)
--cycle;

\addplot [thick, steelblue49115161, forget plot]
table {%
0 -34.6524087342331
1 -30.0290744689934
2 -14.2447703695459
3 -19.4147363316713
4 -25.3392403545484
5 -12.324011203288
6 -13.9292514324523
7 -16.1006094092136
8 -20.2629786476126
9 -16.5672628561435
10 -12.1317637498327
11 -11.7905838247665
12 -18.5420510804342
13 -20.5218680797156
14 -14.0424976024038
15 -12.194743278526
16 -12.33857384524
17 -9.20412581726404
18 -17.2945337435526
19 -9.30949467637911
20 -13.5348894547469
21 -11.3974853750931
22 -9.35223069319622
23 -15.3060276186383
24 -17.4442840145298
25 -8.73860141400487
26 -8.50682261078436
27 -8.72328575291445
28 -10.7386295280016
29 -8.82520180149912
30 -12.8043312332133
31 -8.63544995041036
32 -12.573477673621
33 -12.6726669049921
34 -12.7068358160494
35 -12.6111408379893
36 -10.2995715201429
37 -10.6913916005478
38 -17.1694523506224
39 -8.33230205920538
40 -10.6899870061808
41 -10.6158245619072
42 -20.452833642958
43 -11.6302474111964
44 -22.481787772851
45 -20.6688140268069
46 -18.863946473986
47 -18.9363119763682
48 -24.9083811537971
49 -19.1801560589629
50 -19.4771564928866
51 -23.0437648250165
52 -16.2678102493444
53 -20.4355265452882
54 -20.5419083643429
55 -20.5058618666884
56 -20.437950832501
57 -25.2140770382577
58 -18.2639802707734
59 -22.6593283754758
60 -25.0116642872521
61 -25.1535923163319
62 -26.7450050363111
63 -15.0304239724793
64 -18.5537933453617
65 -20.5404984758769
66 -16.3502339993854
67 -20.7965666261519
68 -20.7800296216735
69 -27.0051179831761
70 -21.1173316620647
71 -16.7290011316061
72 -20.3969067137466
73 -19.694345388575
74 -16.5844571887645
75 -20.6233139899267
76 -20.3794249559272
77 -18.3149889453388
78 -24.7340505386564
79 -22.5246828093827
80 -15.9722422876351
81 -20.5719181906303
82 -22.543296347334
83 -22.748413737025
84 -7.39884043077736
};
\addplot [thick, peru22412844, forget plot]
table {%
0 -42.8474541494526
1 -37.905508310849
2 -30.2516366968497
3 -33.7818746701292
4 -37.6057065471065
5 -37.3557813282509
6 -35.085893063479
7 -39.1894908050559
8 -37.0984158526489
9 -37.1768895065373
10 -37.2593721152834
11 -37.3103613018558
12 -37.3118800032131
13 -37.2804965874155
14 -37.2496525654019
15 -37.2505282487928
16 -37.2749787830652
17 -37.3272067430888
18 -35.6535651284105
19 -37.5114847766324
20 -35.5136681060983
21 -32.0310829485165
22 -37.7178857596508
23 -37.7399535543834
24 -35.9088991241795
25 -30.7528784826818
26 -36.5414665302238
27 -36.4948785215857
28 -42.1699664644166
29 -35.9681908774183
30 -37.2080966200742
31 -36.3530669527592
32 -34.4198316762838
33 -34.5148734618655
34 -39.0134745410912
35 -35.640275196622
36 -37.6537476572204
37 -38.5425379632133
38 -38.544749283272
39 -39.0960348597838
40 -38.6479504684611
41 -38.1088334724034
42 -34.5661310959116
43 -31.6964198485833
44 -31.5374391139953
45 -31.6694186221941
46 -31.8617301285751
47 -34.2451643153779
48 -32.0413982109557
49 -32.0424602791048
50 -31.9597912651379
51 -36.2331820256818
52 -31.5424107558323
53 -31.2275380026478
54 -32.9488917608418
55 -32.4451461499557
56 -29.7787599080861
57 -31.4018705343539
58 -28.9560269229739
59 -28.7692531088118
60 -30.8741231189903
61 -28.5719939286497
62 -28.3803213460237
63 -30.3703219236582
64 -28.0112792254294
65 -27.9690117614876
66 -28.022072208918
67 -28.12345521722
68 -30.4727973095317
69 -30.5442482341296
70 -28.3879736336045
71 -28.4680473064619
72 -28.5837074547202
73 -28.7128718334519
74 -28.7653831427876
75 -28.7102720244524
76 -30.8638692375627
77 -28.4269437565555
78 -28.2129396704472
79 -28.054975318784
80 -30.1707632235086
81 -27.9419852072829
82 -30.1374371397283
83 -28.1171695983336
84 -7.00288849031935
};
\addplot [thick, seagreen5814558, forget plot]
table {%
0 -20.5787477677202
1 -11.1876332460172
2 -9.35906566482641
3 -9.18220331758949
4 -8.37402121493507
5 -7.91913770763457
6 -7.63583579084692
7 -7.46721607131601
8 -7.77184435235969
9 -8.09292078111974
10 -8.38832955608902
11 -8.15469548747792
12 -8.25865912423824
13 -8.24508589546507
14 -8.0797294043452
15 -8.28238338892864
16 -8.59502202271837
17 -9.07116053537
18 -9.07140550374574
19 -9.47468210791935
20 -9.66816267800152
21 -9.5722859831979
22 -9.62630993226659
23 -9.51983312617195
24 -9.4448546673799
25 -8.98144277560063
26 -8.98498466738254
27 -9.05485441705161
28 -9.00106382058992
29 -9.1167902607834
30 -9.11285900007621
31 -9.09805116088996
32 -8.63119588894632
33 -8.58400259927663
34 -8.5679472606189
35 -8.43879106897013
36 -8.63894649123444
37 -8.78057495709674
38 -8.94306575835619
39 -8.65810897434592
40 -8.71892195360228
41 -8.72370945498954
42 -25.1671171076999
43 -29.0609420757841
44 -29.0323006103299
45 -29.07278489106
46 -25.0788248559559
47 -27.2967689254081
48 -27.2398079040671
49 -25.6999184086115
50 -25.9392338591438
51 -29.3848020052379
52 -25.4677206485933
53 -20.8533215254635
54 -26.7211244375217
55 -26.6499758525581
56 -25.5096280112769
57 -27.0216954768678
58 -29.2145898647768
59 -26.9962459762685
60 -24.9806354427948
61 -29.0133326079582
62 -24.9590936801996
63 -23.1063729078038
64 -26.8624279519447
65 -29.0138312279332
66 -27.3945185954965
67 -26.9745772953579
68 -27.0672694975366
69 -29.2783454244262
70 -24.8283622330657
71 -24.7876553543294
72 -29.0992114389603
73 -27.1613977113414
74 -23.3485593313111
75 -28.9702643479204
76 -28.9501994970001
77 -26.8830644712497
78 -29.1875432985519
79 -29.3193303575863
80 -27.3975901309602
81 -29.5345244273002
82 -29.5145790165133
83 -29.37726388048
84 -50
};

\nextgroupplot[
tick align=outside,
tick pos=left,
x grid style={darkgray176},
xlabel={},
xmin=-0.5, xmax=2.5,
xtick style={color=black},
xtick={0,1,2},
xticklabels={HYB,GFS,GBS},
y grid style={darkgray176},
ylabel={Reward},
ymajorgrids,
ymin=-52.5, ymax=0,
ytick style={color=black}
]

\addplot [line width=0.9pt, darkslategray66, forget plot]
table {%
-0.266666666666667 -22.406075632801
-0.266666666666667 -17.906634662328
};
\addplot [line width=0.9pt, darkslategray66, forget plot]
table {%
0.733333333333333 -31.3675364398205
0.733333333333333 -26.3366255386425
};
\addplot [line width=0.9pt, darkslategray66, forget plot]
table {%
1.73333333333333 -30.219990631704
1.73333333333333 -25.4583719060793
};
\addplot [line width=0.9pt, darkslategray66, forget plot]
table {%
0 -33.4246463720669
0 -26.6790221726773
};
\addplot [line width=0.9pt, darkslategray66, forget plot]
table {%
1 -18.6066873566595
1 -12.8556274621622
};
\addplot [line width=0.9pt, darkslategray66, forget plot]
table {%
2 -48.7437861852198
2 -45.2665522402734
};
\addplot [line width=0.9pt, darkslategray66, forget plot]
table {%
0.266666666666667 -11.6934702744791
0.266666666666667 -8.81124153899836
};
\addplot [line width=0.9pt, darkslategray66, forget plot]
table {%
1.26666666666667 -44.6259099677549
1.26666666666667 -39.2308983171742
};
\addplot [line width=0.9pt, darkslategray66, forget plot]
table {%
2.26666666666667 -8.72555373115205
2.26666666666667 -8.14656639761289
};
\draw[draw=black,fill=steelblue49115161] (axis cs:-0.4,0) rectangle (axis cs:-0.133333333333333,-20.0574511362965);
\draw[draw=black,fill=peru22412844] (axis cs:0.6,0) rectangle (axis cs:0.866666666666667,-28.8254957810689);
\draw[draw=black,fill=seagreen5814558] (axis cs:1.6,0) rectangle (axis cs:1.86666666666667,-27.7399675354693);
\draw[postaction={pattern=north east lines}, draw=black,fill=steelblue49115161] (axis cs:-0.133333333333333,0) rectangle (axis cs:0.133333333333333,-30.0498822549729);
\draw[postaction={pattern=north east lines}, draw=black,fill=peru22412844] (axis cs:0.866666666666667,0) rectangle (axis cs:1.13333333333333,-15.59551981183);
\draw[postaction={pattern=north east lines}, draw=black, fill=seagreen5814558] (axis cs:1.86666666666667,0) rectangle (axis cs:2.13333333333333,-47.0402162888134);
\draw[postaction={pattern=dots}, draw=black,fill=steelblue49115161] (axis cs:0.133333333333333,0) rectangle (axis cs:0.4,-10.0650200176202);
\draw[postaction={pattern=dots}, draw=black,fill=peru22412844] (axis cs:1.13333333333333,0) rectangle (axis cs:1.4,-42.0554717503078);
\draw[postaction={pattern=dots}, draw=black,fill=seagreen5814558] (axis cs:2.13333333333333,0) rectangle (axis cs:2.4,-8.43971878212522);

\end{groupplot}

\end{tikzpicture}

%% file: plots/C_network.tex
\pgfplotsset{
tick label style={font=\footnotesize},
label style={font=\footnotesize},
legend  style={font=\footnotesize}
}
\begin{tikzpicture}

\begin{groupplot}[
    group style={
        group size=2 by 1, 
        horizontal sep=1.3cm, 
    },
    width=0.53\columnwidth, 
    height=0.5\columnwidth 
]

\definecolor{darkgray176}{RGB}{176,176,176}
\definecolor{peru22412844}{RGB}{255,127,14}
\definecolor{seagreen5814558}{RGB}{44,160,44}
\definecolor{lightgray204}{RGB}{204,204,204}
\definecolor{steelblue49115161}{RGB}{31,119,180}
\definecolor{darkslategray66}{RGB}{66,66,66}
\definecolor{peru22412844}{RGB}{224,128,44}
\definecolor{seagreen5814558}{RGB}{58,145,58}
\definecolor{steelblue49115161}{RGB}{49,115,161}
\definecolor{darkgray176}{RGB}{176,176,176}
\definecolor{darkslategray61}{RGB}{61,61,61}
\definecolor{forestgreen4416044}{RGB}{44,160,44}
\definecolor{lightgray204}{RGB}{204,204,204}
\definecolor{peru22412844}{RGB}{224,128,44}
\definecolor{seagreen5814558}{RGB}{58,145,58}
\definecolor{steelblue49115161}{RGB}{49,115,161}

\nextgroupplot[
legend style={at={(1.2,1.25)},
anchor=north,legend columns=6},
legend cell align={left},
log basis y={10},
minor ytick={0.02,0.03,0.04,0.05,0.06,0.07,0.08,0.09,0.2,0.3,0.4,0.5,0.6,0.7,0.8,0.9,2,3,4,5,6,7,8,9,20,30,40,50,60,70,80,90,200,300,400,500,600,700,800,900,2000,3000,4000,5000,6000,7000,8000,9000,20000,30000,40000,50000,60000,70000,80000,90000},
tick align=outside,
tick pos=left,
x grid style={darkgray176},
xlabel={},
xmin=-0.5, xmax=2.5,
xtick style={color=black},
xtick={0,1,2},
xticklabels={HYB,GFS,GBS},
y grid style={darkgray176},
ylabel={Delivery time [ms]},
ymajorgrids,
ymin=0.0157983426095584, ymax=4,
ymode=log,
ytick style={color=black},
ytick={0.1,1,10},
yticklabels={0.1,1,10}
]

\addlegendimage{area legend, draw=black, fill=steelblue49115161}
\addlegendentry{HYB}
\addlegendimage{area legend, draw=black, fill=peru22412844}
\addlegendentry{GFS}
\addlegendimage{area legend, draw=black, fill=seagreen5814558}
\addlegendentry{GBS}
\addlegendimage{area legend, draw=black}
\addlegendentry{ALL}
\addlegendimage{area legend, postaction={pattern=north east lines}, draw=black}
\addlegendentry{HP}
\addlegendimage{area legend, postaction={pattern=dots}, draw=black}
\addlegendentry{LP}

\path [draw=darkslategray61, fill=steelblue49115161]
(axis cs:-0.4,0.568099042198906)
--(axis cs:-0.133333333333333,0.568099042198906)
--(axis cs:-0.133333333333333,1.98593325633975)
--(axis cs:-0.4,1.98593325633975)
--(axis cs:-0.4,0.568099042198906)
--cycle;
\addplot [darkslategray61, forget plot]
table {%
-0.266666666666667 0.568099042198906
-0.266666666666667 0.0945125428608711
};
\addplot [darkslategray61, forget plot]
table {%
-0.266666666666667 1.98593325633975
-0.266666666666667 3.07593434286092
};
\addplot [darkslategray61, forget plot]
table {%
-0.333333333333333 0.0945125428608711
-0.2 0.0945125428608711
};
\addplot [darkslategray61, forget plot]
table {%
-0.333333333333333 3.07593434286092
-0.2 3.07593434286092
};
\path [draw=darkslategray61, fill=peru22412844]
(axis cs:0.6,0.0982811818225786)
--(axis cs:0.866666666666667,0.0982811818225786)
--(axis cs:0.866666666666667,0.120441441180344)
--(axis cs:0.6,0.120441441180344)
--(axis cs:0.6,0.0982811818225786)
--cycle;
\addplot [darkslategray61, forget plot]
table {%
0.733333333333333 0.0982811818225786
0.733333333333333 0.0785395000040267
};
\addplot [darkslategray61, forget plot]
table {%
0.733333333333333 0.120441441180344
0.733333333333333 0.122660800003871
};
\addplot [darkslategray61, forget plot]
table {%
0.666666666666667 0.0785395000040267
0.8 0.0785395000040267
};
\addplot [darkslategray61, forget plot]
table {%
0.666666666666667 0.122660800003871
0.8 0.122660800003871
};
\path [draw=darkslategray61, fill=seagreen5814558]
(axis cs:1.6,1.56042268240769)
--(axis cs:1.86666666666667,1.56042268240769)
--(axis cs:1.86666666666667,2.45263814902492)
--(axis cs:1.6,2.45263814902492)
--(axis cs:1.6,1.56042268240769)
--cycle;
\addplot [darkslategray61, forget plot]
table {%
1.73333333333333 1.56042268240769
1.73333333333333 0.816011571430408
};
\addplot [darkslategray61, forget plot]
table {%
1.73333333333333 2.45263814902492
1.73333333333333 2.81367752521412
};
\addplot [darkslategray61, forget plot]
table {%
1.66666666666667 0.816011571430408
1.8 0.816011571430408
};
\addplot [darkslategray61, forget plot]
table {%
1.66666666666667 2.81367752521412
1.8 2.81367752521412
};
\path [draw=darkslategray61, postaction={pattern=north east lines}, fill=steelblue49115161]
(axis cs:-0.133333333333333,0.106792994879942)
--(axis cs:0.133333333333333,0.106792994879942)
--(axis cs:0.133333333333333,0.716379043261805)
--(axis cs:-0.133333333333333,0.716379043261805)
--(axis cs:-0.133333333333333,0.106792994879942)
--cycle;
\addplot [darkslategray61, forget plot]
table {%
0 0.106792994879942
0 0.0945125428608711
};
\addplot [darkslategray61, forget plot]
table {%
0 0.716379043261805
0 0.995198590913046
};
\addplot [darkslategray61, forget plot]
table {%
-0.0666666666666667 0.0945125428608711
0.0666666666666667 0.0945125428608711
};
\addplot [darkslategray61, forget plot]
table {%
-0.0666666666666667 0.995198590913046
0.0666666666666667 0.995198590913046
};
\path [draw=darkslategray61, postaction={pattern=north east lines}, fill=peru22412844]
(axis cs:0.866666666666667,0.105657502764267)
--(axis cs:1.13333333333333,0.105657502764267)
--(axis cs:1.13333333333333,0.136518138456345)
--(axis cs:0.866666666666667,0.136518138456345)
--(axis cs:0.866666666666667,0.105657502764267)
--cycle;
\addplot [darkslategray61, forget plot]
table {%
1 0.105657502764267
1 0.0928914545490691
};
\addplot [darkslategray61, forget plot]
table {%
1 0.136518138456345
1 0.18821058823929
};
\addplot [darkslategray61, forget plot]
table {%
0.933333333333333 0.0928914545490691
1.06666666666667 0.0928914545490691
};
\addplot [darkslategray61, forget plot]
table {%
0.933333333333333 0.18821058823929
1.06666666666667 0.18821058823929
};
\path [draw=darkslategray61, postaction={pattern=north east lines}, fill=seagreen5814558]
(axis cs:1.86666666666667,0.735882948987721)
--(axis cs:2.13333333333333,0.735882948987721)
--(axis cs:2.13333333333333,0.928123971856291)
--(axis cs:1.86666666666667,0.928123971856291)
--(axis cs:1.86666666666667,0.735882948987721)
--cycle;
\addplot [darkslategray61, forget plot]
table {%
2 0.735882948987721
2 0.561037571432824
};
\addplot [darkslategray61, forget plot]
table {%
2 0.928123971856291
2 0.99885433333687
};
\addplot [darkslategray61, forget plot]
table {%
1.93333333333333 0.561037571432824
2.06666666666667 0.561037571432824
};
\addplot [darkslategray61, forget plot]
table {%
1.93333333333333 0.99885433333687
2.06666666666667 0.99885433333687
};
\path [draw=darkslategray61, postaction={pattern=dots}, fill=steelblue49115161]
(axis cs:0.133333333333333,1.73039842468189)
--(axis cs:0.4,1.73039842468189)
--(axis cs:0.4,2.34039882994425)
--(axis cs:0.133333333333333,2.34039882994425)
--(axis cs:0.133333333333333,1.73039842468189)
--cycle;
\addplot [darkslategray61, forget plot]
table {%
0.266666666666667 1.73039842468189
0.266666666666667 1.18859780555979
};
\addplot [darkslategray61, forget plot]
table {%
0.266666666666667 2.34039882994425
0.266666666666667 3.07593434286092
};
\addplot [darkslategray61, forget plot]
table {%
0.2 1.18859780555979
0.333333333333333 1.18859780555979
};
\addplot [darkslategray61, forget plot]
table {%
0.2 3.07593434286092
0.333333333333333 3.07593434286092
};
\path [draw=darkslategray61, postaction={pattern=dots}, fill=peru22412844]
(axis cs:1.13333333333333,0.0359642500029622)
--(axis cs:1.4,0.0359642500029622)
--(axis cs:1.4,0.0637820000051192)
--(axis cs:1.13333333333333,0.0637820000051192)
--(axis cs:1.13333333333333,0.0359642500029622)
--cycle;
\addplot [darkslategray61, forget plot]
table {%
1.26666666666667 0.0359642500029622
1.26666666666667 0.0198110000013684
};
\addplot [darkslategray61, forget plot]
table {%
1.26666666666667 0.0637820000051192
1.26666666666667 0.107303000007164
};
\addplot [darkslategray61, forget plot]
table {%
1.2 0.0198110000013684
1.33333333333333 0.0198110000013684
};
\addplot [darkslategray61, forget plot]
table {%
1.2 0.107303000007164
1.33333333333333 0.107303000007164
};
\path [draw=darkslategray61, postaction={pattern=dots}, fill=seagreen5814558]
(axis cs:2.13333333333333,1.66600693275393)
--(axis cs:2.4,1.66600693275393)
--(axis cs:2.4,2.46985890405513)
--(axis cs:2.13333333333333,2.46985890405513)
--(axis cs:2.13333333333333,1.66600693275393)
--cycle;
\addplot [darkslategray61, forget plot]
table {%
2.26666666666667 1.66600693275393
2.26666666666667 1.00264089286167
};
\addplot [darkslategray61, forget plot]
table {%
2.26666666666667 2.46985890405513
2.26666666666667 2.81367752521412
};
\addplot [darkslategray61, forget plot]
table {%
2.2 1.00264089286167
2.33333333333333 1.00264089286167
};
\addplot [darkslategray61, forget plot]
table {%
2.2 2.81367752521412
2.33333333333333 2.81367752521412
};
\addplot [darkslategray61, forget plot]
table {%
-0.4 1.7432506337455
-0.133333333333333 1.7432506337455
};
\addplot [forestgreen4416044, mark=*, mark options={solid,fill=white,draw=black}, only marks, forget plot]
table {%
-0.266666666666667 0.895913446911595
};
\addplot [darkslategray61, forget plot]
table {%
0.6 0.109146121216435
0.866666666666667 0.109146121216435
};
\addplot [forestgreen4416044, mark=*, mark options={solid,fill=white,draw=black}, only marks, forget plot]
table {%
0.733333333333333 0.106560030261423
};
\addplot [darkslategray61, forget plot]
table {%
1.6 2.0216585873301
1.86666666666667 2.0216585873301
};
\addplot [forestgreen4416044, mark=*, mark options={solid,fill=white,draw=black}, only marks, forget plot]
table {%
1.73333333333333 1.86549910566908
};
\addplot [darkslategray61, forget plot]
table {%
-0.133333333333333 0.183311459683594
0.133333333333333 0.183311459683594
};
\addplot [forestgreen4416044, mark=*, mark options={solid,fill=white,draw=black}, only marks, forget plot]
table {%
0 0.237905942747481
};
\addplot [darkslategray61, forget plot]
table {%
0.866666666666667 0.113757420258634
1.13333333333333 0.113757420258634
};
\addplot [forestgreen4416044, mark=*, mark options={solid,fill=white,draw=black}, only marks, forget plot]
table {%
1 0.128590920461481
};
\addplot [darkslategray61, forget plot]
table {%
1.86666666666667 0.836974478887803
2.13333333333333 0.836974478887803
};
\addplot [forestgreen4416044, mark=*, mark options={solid,fill=white,draw=black}, only marks, forget plot]
table {%
2 0.794954456004452
};
\addplot [darkslategray61, forget plot]
table {%
0.133333333333333 1.8360845155003
0.4 1.8360845155003
};
\addplot [forestgreen4416044, mark=*, mark options={solid,fill=white,draw=black}, only marks, forget plot]
table {%
0.266666666666667 1.68773412665231
};
\addplot [darkslategray61, forget plot]
table {%
1.13333333333333 0.0491650000036258
1.4 0.0491650000036258
};
\addplot [forestgreen4416044, mark=*, mark options={solid,fill=white,draw=black}, only marks, forget plot]
table {%
1.26666666666667 0.045915021298354
};
\addplot [darkslategray61, forget plot]
table {%
2.13333333333333 2.05689885987316
2.4 2.05689885987316
};
\addplot [forestgreen4416044, mark=*, mark options={solid,fill=white,draw=black}, only marks, forget plot]
table {%
2.26666666666667 1.98269521856078
};

\nextgroupplot[
legend cell align={left},
legend style={
  fill opacity=0.8,
  draw opacity=1,
  text opacity=1,
  at={(0.03,0.97)},
  anchor=north west,
  draw=lightgray204
},
tick align=outside,
tick pos=left,
x grid style={darkgray176},
xlabel={},
xmin=-0.5, xmax=2.5,
xtick style={color=black},
xtick={0,1,2},
xticklabels={HYB,GFS,GBS},
y grid style={darkgray176},
ylabel={PLR [UL]},
ymajorgrids,
ymin=0, ymax=1,
ytick style={color=black}
]
\addplot [line width=0.9pt, darkslategray66, forget plot]
table {%
-0.266666666666667 0.189241071428571
-0.266666666666667 0.285758928571429
};
\addplot [line width=0.9pt, darkslategray66, forget plot]
table {%
0.733333333333333 0.326741071428571
0.733333333333333 0.4446875
};
\addplot [line width=0.9pt, darkslategray66, forget plot]
table {%
1.73333333333333 0.417767857142857
1.73333333333333 0.532142857142857
};
\addplot [line width=0.9pt, darkslategray66, forget plot]
table {%
0 0.325
0 0.482142857142857
};
\addplot [line width=0.9pt, darkslategray66, forget plot]
table {%
1 0
1 0
};
\addplot [line width=0.9pt, darkslategray66, forget plot]
table {%
2 0.9
2 0.978571428571429
};
\addplot [line width=0.9pt, darkslategray66, forget plot]
table {%
0.266666666666667 0.0357142857142857
0.266666666666667 0.114285714285714
};
\addplot [line width=0.9pt, darkslategray66, forget plot]
table {%
1.26666666666667 0.696428571428571
1.26666666666667 0.85
};
\addplot [line width=0.9pt, darkslategray66, forget plot]
table {%
2.26666666666667 0
2.26666666666667 0
};
\draw[draw=black,fill=steelblue49115161] (axis cs:-0.4,0) rectangle (axis cs:-0.133333333333333,0.2375);
\draw[draw=black,fill=peru22412844] (axis cs:0.6,0) rectangle (axis cs:0.866666666666667,0.385714285714286);
\draw[draw=black,fill=seagreen5814558] (axis cs:1.6,0) rectangle (axis cs:1.86666666666667,0.471428571428571);
\draw[postaction={pattern=north east lines}, draw=black,fill=steelblue49115161] (axis cs:-0.133333333333333,0) rectangle (axis cs:0.133333333333333,0.403571428571429);
\draw[postaction={pattern=north east lines}, draw=black,fill=peru22412844] (axis cs:0.866666666666667,0) rectangle (axis cs:1.13333333333333,0);
\draw[postaction={pattern=north east lines}, draw=black, fill=seagreen5814558] (axis cs:1.86666666666667,0) rectangle (axis cs:2.13333333333333,0.942857142857143);
\draw[postaction={pattern=dots}, draw=black,fill=steelblue49115161] (axis cs:0.133333333333333,0) rectangle (axis cs:0.4,0.0714285714285714);
\draw[postaction={pattern=dots}, draw=black,fill=peru22412844] (axis cs:1.13333333333333,0) rectangle (axis cs:1.4,0.771428571428571);
\draw[postaction={pattern=dots}, draw=black,fill=seagreen5814558] (axis cs:2.13333333333333,0) rectangle (axis cs:2.4,0);

\end{groupplot}

\end{tikzpicture}